%% file: preprint_pra.tex
\documentclass[
 reprint,
 superscriptaddress,
 preprintnumbers,
 nobibnotes,
 nofootinbib,
 longbibliography,
 amsmath,amssymb,
 aps,pra
]{revtex4-2} 
\input{preamble}

\usepackage{array}
\graphicspath{ {./Figures/} }
\usepackage[colorlinks=true, linkcolor=blue, citecolor=blue]{hyperref}
\usepackage{algorithm}
\usepackage[noend]{algpseudocode}
\usepackage{tikz}
\usepackage{placeins} 
\usepackage{dcolumn}
 
\begin{document}

\title{
Qubit–Qumode Quantum Phase Estimation for Cavity Quantum Electrodynamics
}

\author{Loris Delafosse}
\affiliation{Laboratoire de Chimie Quantique de Strasbourg, UMR 7177 - Institute of Chemistry, CNRS/University of Strasbourg, 4 rue Blaise Pascal, 67000 Strasbourg, France}
\affiliation{Quantum dynamics of nano-objects, UMR 7504 - IPCMS, CNRS/University of Strasbourg, 23 rue du Loess, 67034 Strasbourg Cedex 2 BP 43, France}

\author{Even Chiari}
\affiliation{Laboratoire de Chimie Quantique de Strasbourg, UMR 7177 - Institute of Chemistry, CNRS/University of Strasbourg, 4 rue Blaise Pascal, 67000 Strasbourg, France}
\affiliation{Quantum dynamics of nano-objects, UMR 7504 - IPCMS, CNRS/University of Strasbourg, 23 rue du Loess, 67034 Strasbourg Cedex 2 BP 43, France}

\author{Romain Hamard}
\affiliation{Quantum dynamics of nano-objects, UMR 7504 - IPCMS, CNRS/University of Strasbourg, 23 rue du Loess, 67034 Strasbourg Cedex 2 BP 43, France}
 
\author{Saad Yalouz}
\email{saad.yalouz@cnrs.fr}
\affiliation{Quantum dynamics of nano-objects, UMR 7504 - IPCMS, CNRS/University of Strasbourg, 23 rue du Loess, 67034 Strasbourg Cedex 2 BP 43, France}

\begin{abstract} 

In this work, we develop a hybrid qubit--qumode quantum phase estimation algorithm tailored to cavity quantum electrodynamics, with particular emphasis on resolving polaritonic Rabi splittings.\linebreak
In our approach, a single ancillary qumode controls the evolution generated by the Pauli--Fierz Hamiltonian on a hybrid register encoding the molecular electronic structure and the cavity field. \linebreak 
The polaritonic energies are then read out from the momentum quadrature of the ancillary qumode. \linebreak
From this protocol, we analyze three measurement strategies for extracting the Rabi splitting, highlighting the interplay between spectral resolution, statistical precision, and initial state preparation. 
We then introduce an explicit circuit architecture for the controlled Pauli--Fierz evolution using a first-order Trotter product formula. We decompose each Trotter term exactly into elementary gates available on hybrid qubit--qumode platforms either natively or through compilation, yielding a polynomial entangling-gate count. 
We further show that squeezing the ancillary qumode acts as a
dilation of the effective simulation time, improving the spectral
resolution at a fixed number of Trotter steps.  
Finally, we apply our hybrid qubit--qumode circuit and measurement strategies to
resolve the polaritonic Rabi splitting in numerical emulations of H$_2$
coupled to an optical cavity. \linebreak
The results illustrate how the
pseudo-time parameter and the degree of ancilla squeezing can be tuned to reach a target accuracy. 
We also demonstrate that starting from a simple light--matter product state, experimentally accessible squeezing levels suffice to resolve the polaritonic doublet at fixed circuit depth, and to recover the Rabi splitting within 0.05~mHa of the QED-FCI reference.

\end{abstract}

\maketitle

\section*{Introduction}

Cavity quantum electrodynamics (QED) investigates the phenomena that arise when molecules or extended materials interact with the quantized electromagnetic field confined in optical cavities.
In this context, light and matter hybridize to form quantum states called \textit{polaritons}, whose properties differ from those of their bare light and matter components.
The possibility of tuning these properties through the cavity environment has attracted considerable interest in both chemistry and physics~\cite{ebbesen2016hybrid,ebbesen2023introduction}.
Experimental studies have shown that light--matter coupling in cavities can modify a range of molecular and material processes, such as chemical reactivity~\cite{hutchison2012modifying,thomas2016ground,lather2019cavity}, charge transfer~\cite{orgiu2015conductivity,fei2025polariton}, and energy transport~\cite{sandik2024cavity,zhong2016non,rozenman2018long}.

Despite this experimental progress, the theoretical modeling of cavity QED phenomena, such as those at play in polaritonic chemistry, remains a major challenge.
This difficulty stems from the hybrid nature of the underlying problem: focusing on cavity chemistry as described by the (non-relativistic) Pauli--Fierz Hamiltonian~\cite{cohen1987photons, cohen1996processus}, polaritonic states are obtained by solving a many-body Schrödinger equation that couples the electronic structure of molecules (fermions) to the quantized photonic field of the cavity (bosons).
Solving this hybrid fermion--boson problem naturally calls for the development of efficient and well-adapted methods, which has been extensively addressed on \textit{classical computers} by extending \textit{ab initio} electronic structure methods to treat the photonic field at the quantum level.
These approaches range from wavefunction theory~\cite{schnappinger2023cavity, haugland2020coupled, riso2022molecular, mordovina2020polaritonic, mctague2022non, vu2024cavity, matousek2024polaritonic} to density functional theory~\cite{ruggenthaler2014quantum, tokatly2013time}, and also include perturbative approaches~\cite{ascani2026second, bauer2023perturbation, cui2024variational, moutaoukal2025strong} (see Refs.~\cite{ruggenthaler2018quantum,mandal2023theoretical, ruggenthaler2023understanding, foley2023ab} for extensive reviews).

In parallel with these efforts, \textit{quantum computers} have also started to attract growing interest as a means of addressing the challenges of cavity QED.
In this context, most contributions to date have focused on near-term algorithms, in particular variational quantum eigensolvers and related methods based on ansatz circuits~\cite{pavosevic2021polaritonic, hassan2024simulating, sheng2025quantum, warren2025quantum}.
Along these lines, some of the present authors have explored ways to leverage  
higher-dimensional units of quantum information (beyond qubits) for describing polaritonic spectral features in molecular systems~\cite{chiari2025abinitio}.
Beyond these near-term developments, comparatively few works have explored methods suited to more advanced, fault-tolerant quantum architectures. 
Among these, one can mention efforts towards the real-time simulation
of the Pauli--Fierz Hamiltonian in first
quantization~\cite{Mukhopadhyay2024PauliFierz}, the extended
Jaynes--Cummings models~\cite{nguyen2025endtoend,tudorovskaya2024quantum}, and the
Tavis--Cummings model~\cite{sarkar2026simulating}.

Remarkably, in spite of all these efforts, and to the best of our
knowledge, no work has yet been dedicated to the development of quantum
phase estimation (QPE) for cavity QED, although this cornerstone
fault-tolerant algorithm \cite{kitaev1996abelian,nielsen2010chap5.2} offers a natural route to extract polaritonic
eigenenergies from controlled time evolution.\linebreak
In the present work, we
address this gap by designing a QPE protocol specifically tailored to
resolve polaritonic spectra as described by the Pauli--Fierz
Hamiltonian.

To this end, we adopt an emerging computational paradigm based on
hybrid qubit--qumode architectures, which combines discrete-variable
units (\textit{qubits}) with continuous-variable ones
(\textit{qumodes})~\cite{andersen2015hybrid,liu2026hybrid}. Since
qumodes are themselves quantum harmonic oscillators, they naturally
encode bosonic degrees of freedom~\cite{knapik2025quantum,
kalajdzievski2018continuous, yalouz2021encoding}, which makes this
framework particularly well suited to cavity QED
problems~\cite{chiari2025abinitio}. This route is all the more promising as hybrid qubit–qumode hardware is now emerging, notably on superconducting~\cite{campagne2020quantum, eickbusch2022fast,diringer2024conditional,brock2025quantum,cai2025quantum} and trapped-ion devices~\cite{fluhmann2019encoding,whitlow2023quantum, than2025observation,araz2025hybrid}.
In these systems, qubits (e.g., transmons or internal states of ions) interact with physical
oscillators, such as microwave resonators or motional modes, which
natively host bosonic excitations. Lying at the crossroads between
digital and analog quantum computation, such
hybrid architectures open the way toward more versatile quantum
simulations, including the description of fermion--boson
systems~\cite{crane2026hybrid,kumar2025digital,casanova2011quantum,mezzacapo2012digital,
lamata2014efficient,macridin2018digital, araz2025hybrid,araz2026quantum}.

Inspired by this hybrid paradigm, the QPE approach presented in this work relies on the use of qubit and qumode units of information at two different levels: \textit{(i)} the time evolution of the polaritonic problem itself, in which qubits describing the electronic structure of the molecule, directly coupled to a qumode describing the cavity photon mode, and \textit{(ii)} a single ancillary qumode used to control this time evolution.\linebreak
Note that the idea of single-qumode QPE was originally proposed (in a different context
from cavity QED) by
Liu \textit{et al.}~\cite{liu2016powerqumode}, who formulated the protocol in terms of an ideal
qumode-controlled evolution (see also Refs.~\cite{elliott2023nondestructively,lin2025analog}
for related approaches).
Here, we go beyond this idealized picture and provide an explicit circuit decomposition of the qumode-controlled time evolution generated by the Pauli--Fierz Hamiltonian, in terms of realistic primitives accessible on different hardware platforms.

The paper is organized as follows. In Sec.~\ref{sec:polaritonic_spectroscopy}, we introduce the Pauli--Fierz Hamiltonian and discuss the polaritonic Rabi splitting arising from the hybridization of light and matter degrees of freedom, which will serve as a guiding thread throughout this work. In Sec.~\ref{sec:hybrid_qpe}, we present the hybrid qubit--qumode QPE protocol, discuss the measurement strategies and the role of ancilla squeezing in resolving this splitting, and detail the decomposition of the circuit into elementary hybrid gates. In Sec.~\ref{sec:emulation}, we apply this protocol to H$_2$ in an optical cavity, and show how the Rabi splitting can be resolved through numerical emulations. Conclusions and perspectives are finally drawn in Sec.~\ref{sec:conclusion}.

\section{Polaritonic Spectroscopy}
\label{sec:polaritonic_spectroscopy}

We present here the cavity QED framework considered to describe a molecular system interacting with an optical cavity.
First, we introduce the Pauli--Fierz Hamiltonian and detail its different contributions.
Then, we discuss the polaritonic Rabi splitting that emerges from light-induced avoided crossings, and whose accurate resolution motivates the quantum computing developments presented in the following sections.

\subsection{Pauli--Fierz Hamiltonian}

Throughout this work, we adopt the point of view of \textit{ab initio} polaritonic quantum chemistry~\cite{ruggenthaler2018quantum, mandal2023theoretical, ruggenthaler2023understanding, foley2023ab}, which describes from first principles the coupling between the electronic structure of a molecular system and a single quantized electromagnetic mode of an optical cavity.
Within the Born--Oppenheimer and long-wavelength ({\em i.e.} dipole) approximations, such a system is governed by the Pauli--Fierz Hamiltonian, which can be decomposed into three contributions (in atomic units):
\begin{equation}
\hat H =
\widetilde H_{\mathrm{mol}}
+\hat H_{\mathrm{cav}}
+\hat H_{\mathrm{mol-cav}} \ ,
\label{eq:PF_Hamiltonian}
\end{equation}
which respectively describe the (cavity-dressed) molecular degrees of freedom, the cavity field, and the light--matter interaction between them.
As discussed in Sec.~\ref{sec:hybrid_qpe}, this decomposition will serve as the starting point for quantum circuit developments.

Starting with the molecular part, the standard quantum chemistry electronic structure
Hamiltonian reads in second quantization~\cite{helgaker2013molecular}
\begin{equation}
\hat H_{\mathrm{mol}}
=
\sum_{pq} h_{pq}\hat E_{pq}
+
\frac{1}{2}\sum_{pqrs}g_{pqrs}\hat e_{pqrs}
+
E_{\mathrm{nuc}} \ ,
\label{eq:molecular_hamiltonian}
\end{equation}
where $E_{\mathrm{nuc}}$ is the nuclear repulsion energy, and $h_{pq}$
and $g_{pqrs}$ are the one- and two-electron integrals given by
\begin{equation}
h_{pq}
=
\int
\varphi_p^*(\mathbf r)
\left(
-\frac{1}{2}\nabla^2
-\sum_A\frac{Z_A}{|\mathbf r-\mathbf R_A|}
\right)
\varphi_q(\mathbf r)\,d\mathbf r \ ,
\label{eq:one_electron_integrals}
\end{equation}
\begin{equation}
g_{pqrs}
=
\iint
\frac{
\varphi_p^*(\mathbf r_1)
\varphi_r^*(\mathbf r_2)
\varphi_q(\mathbf r_1)
\varphi_s(\mathbf r_2)
}{
|\mathbf r_1-\mathbf r_2|
}
\,d\mathbf r_1\,d\mathbf r_2 \ .
\label{eq:two_electron_integrals}
\end{equation}
Here, $\{\varphi_p\}$ denotes a finite orthonormal basis of spatial
molecular orbitals (MOs), while $Z_A$ and $\mathbf R_A$ are the charge and
position of the nucleus $A$.
The spin-free one- and two-electron excitation operators are defined as
\begin{equation}
\hat E_{pq}
=
\sum_{\sigma}
\hat a_{p\sigma}^{\dagger}\hat a_{q\sigma} \ ,
\qquad
\hat e_{pqrs}
=
\sum_{\sigma\tau}
\hat a_{p\sigma}^{\dagger}
\hat a_{r\tau}^{\dagger}
\hat a_{s\tau}
\hat a_{q\sigma} \ ,
\end{equation}
where $\hat a_{p\sigma}^{\dagger}$ ($\hat a_{p\sigma}$) creates
(annihilates) an electron with spin $\sigma$ in the spatial orbital
$\varphi_p$.

In the presence of the cavity, an additional purely molecular term
emerges: the so-called \textit{dipole self-energy}.
Here, we absorb it into the molecular contribution,
thus defining a ``cavity-dressed'' molecular Hamiltonian
\begin{equation}
\widetilde H_{\mathrm{mol}}
=
\hat H_{\mathrm{mol}}
+
\frac{1}{2}
\left(
\boldsymbol{\lambda}\cdot\hat{\mathbf d}
\right)^2 \ ,
\label{eq:dse_molecular_hamiltonian}
\end{equation}
where the vector $\boldsymbol{\lambda}=(\lambda_x,\lambda_y,\lambda_z)$
encodes both the light--matter coupling strength and the polarization of
the cavity mode, and
$\hat{\mathbf d}=(\hat d_x,\hat d_y,\hat d_z)$ is the total molecular
dipole operator.
For a fixed number of electrons $N_e$, each Cartesian component of this
operator reads
\begin{equation}
\hat d_\mu
=
\sum_{pq}d_{pq}^{\mu}\hat E_{pq} \ ,
\ \text{ with } \
d_{pq}^{\mu}
=
d_{pq}^{e,\mu}
+
\delta_{pq}\frac{d_{\mathrm{nuc}}^\mu}{N_e} \ ,
\label{eq:dipole_operator}
\end{equation}
with $\mu\in\{x,y,z\}$, and where we introduced the electronic dipole
integrals and the (classical) nuclear dipole
\begin{equation}
d_{pq}^{e,\mu}
=
-\int
\varphi_p^*(\mathbf r)\,r_\mu\,
\varphi_q(\mathbf r)\,d\mathbf r \qcomma
d_{\mathrm{nuc}}^\mu
=
\sum_A Z_A R_{A,\mu} \ .
\label{eq:dipole_integrals}
\end{equation}
Here, $r_\mu$ is the $\mu$-th Cartesian component of the electronic
position $\mathbf r$, while $Z_A$ and $R_{A,\mu}$ denote the charge and
the $\mu$-th Cartesian component of the position of nucleus $A$.
Note that all electronic and nuclear positions are defined with respect
to the same origin, and that the nuclear contribution to the dipole
remains constant at a fixed nuclear geometry.
Importantly, although the dipole self-energy term depends on the cavity coupling
$\boldsymbol{\lambda}$, it only acts on the electronic degrees of freedom,
and not on the photonic ones.
Its inclusion in $\widetilde H_{\mathrm{mol}}$ can then be seen as a simple
reorganization of the electronic integrals, which does not introduce any additional
approximation~\cite{alessandro2025complete,castagnola2024polaritonic}.

Turning now to the photonic part, the cavity field is described as a
single harmonic oscillator,
\begin{equation}
\hat H_{\mathrm{cav}}
=
\omega_{\mathrm{cav}}
\hat b_{\mathrm{cav}}^\dagger
\hat b_{\mathrm{cav}} \ ,
\label{eq:cavity_hamiltonian}
\end{equation}
where $\omega_{\mathrm{cav}}$ is the cavity frequency, and
$\hat b_{\mathrm{cav}}^\dagger$ ($\hat b_{\mathrm{cav}}$) creates
(annihilates) a photon in the cavity mode.
Note that the constant zero-point energy is omitted here.

\begin{figure*}[t]
    \centering
    \includegraphics[width=\textwidth]{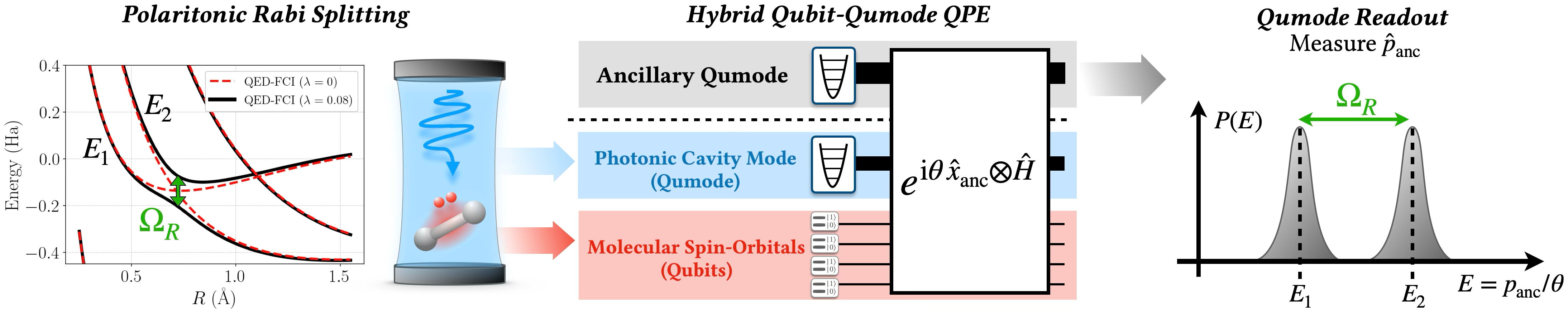}
    \caption{
    Hybrid qubit--qumode QPE for resolving the polaritonic Rabi splitting of H$_2$ coupled to a single cavity mode. \linebreak
    Left panel: Energy curves and Rabi splitting $\Omega_R$ of the first two excited polaritonic states as a function of the H--H distance, obtained from QED-FCI calculations in the STO-3G basis using $\omega_{\rm cav} = 1$~Ha and a cavity field polarized along the molecular axis, with coupling strength $\lambda = 0.08$ (black) or $\lambda = 0$ (red). Calculations were performed with the QuantNBody package~\cite{yalouz2022quantnbody}.
    Middle panel: Hybrid quantum circuit for the controlled evolution generated by the Pauli--Fierz Hamiltonian (see Eq.~\eqref{eq:PF_Hamiltonian}). Four qubits encode the molecular spin-orbitals, one qumode represents the cavity, and an ancillary qumode controls the time evolution through its position quadrature $\hat{x}_{\rm anc}$.
    Right panel: Energy distribution $P(E)$ obtained by measuring the ancillary momentum quadrature and rescaling the outcome as $p_{\rm anc}/\theta$. The two peaks correspond to the polaritonic energies forming the Rabi splitting $\Omega_R$. }
    \label{fig:story}
\end{figure*}

Finally, the light--matter interaction couples the molecular dipole to
the cavity field through photon creation and annihilation processes,
\begin{equation}
\hat H_{\mathrm{mol-cav}}
=
-\sqrt{\frac{\omega_{\mathrm{cav}}}{2}}
\left(
\boldsymbol{\lambda}\cdot\hat{\mathbf d}
\right)
\left(
\hat b_{\mathrm{cav}}^\dagger
+
\hat b_{\mathrm{cav}}
\right) \ .
\label{eq:light_matter_hamiltonian}
\end{equation}

\subsection{Polaritonic Rabi Splitting}
\label{sec:Discussion_Rabi_splitting}

To access the spectrum of the polaritonic system governed by the Pauli--Fierz Hamiltonian, one has to solve the
stationary Schr\"odinger equation
\begin{equation}
\hat H|\Psi_k\rangle
=
E_k|\Psi_k\rangle \ ,
\label{eq:polaritonic_eigenproblem}
\end{equation}
whose solutions provide the polaritonic energies $E_k$ and eigenstates
$|\Psi_k\rangle$, the index $k=0,1,2,\ldots$ labelling the polaritonic
states by increasing energy.
Within the QED full configuration interaction (QED-FCI) framework, these
eigenstates are expanded in a product basis of electronic and photonic
states,
\begin{equation}
|\Psi_k\rangle
=
\sum_I
\sum_{n=0}^{n_{\mathrm{max}}}
C_{In}^{(k)}
|\Phi_I\rangle\otimes|n\rangle_{\mathrm{cav}} \ ,
\label{eq:QED_FCI_expansion}
\end{equation}
where $|\Phi_I\rangle$ denotes an electronic Slater determinant and
$|n\rangle_{\mathrm{cav}}$ a cavity Fock state containing $n$ photons
(with $n_{\mathrm{max}}$ the photon cutoff).
The exact diagonalization of $\hat H$ in this basis, within the chosen
MO basis and photon cutoff, provides the QED-FCI reference results
against which our quantum algorithms will be benchmarked.

As in the purely electronic case, the evolution of the polaritonic
energies with the nuclear geometry defines a set of polaritonic potential
energy surfaces.
The light--matter coupling can significantly modify the structure
of these surfaces, giving rise to light-induced avoided crossings (see Refs.~\cite{chiari2025abinitio,moiseyev2008laser,vsindelka2011strong,csehi2017competition,csehi2019ultrafast,fabri2021born}).
We illustrate this phenomenon in the left panel of Fig.~\ref{fig:story}
for the H$_2$ molecule coupled to a single cavity mode (this system will
serve as our main testbed throughout this work).
The polaritonic (adiabatic) potential energy surfaces obtained with a
finite light--matter coupling are shown in black, while the red curves
correspond to the uncoupled case ($\boldsymbol{\lambda}=\mathbf 0$).
See the figure's caption for more details on the simulation.
In the absence of coupling, two of these curves cross.
The light--matter interaction lifts this degeneracy, giving rise to two
hybrid polaritonic branches, $|\Psi_1\rangle$ and $|\Psi_2\rangle$,
separated by the so-called polaritonic Rabi splitting
\begin{equation}
\Omega_R = E_2(R^*) - E_1(R^*) \ ,
\label{eq:rabi_splitting}
\end{equation}
where $R^*\sim 0.74$\AA{} denotes the internuclear distance at which the avoided
crossing occurs (green arrow in Fig.~\ref{fig:story}).
Around resonance, these two polaritonic states can be approximated, up to a
relative sign convention, as
\begin{equation}
|\Psi_{1}\rangle, |\Psi_{2}\rangle \simeq
\frac{1}{\sqrt{2}}
\Big(
|\psi_{\rm mol}^g\rangle\otimes|1\rangle_{\mathrm{cav}}
\pm
|\psi_{\rm mol}^e\rangle\otimes|0\rangle_{\mathrm{cav}}
\Big) \ ,
\label{eq:two_level_polaritons}
\end{equation}
where $|\psi_{\rm mol}^g\rangle$ and $|\psi_{\rm mol}^e\rangle$ denote the relevant ground
and excited eigenstates of the bare molecular Hamiltonian (which are
themselves linear combinations of Slater determinants).
The two light--matter configurations involved in Eq.~\eqref{eq:two_level_polaritons}, namely the molecule in its electronic
ground state with one photon in the cavity, and the molecule in an
electronically excited state with no photon, are precisely those whose
uncoupled (red) curves cross in Fig.~\ref{fig:story}.
Such equal-weight superpositions reflect a strong entanglement between
the electronic and photonic degrees of freedom.
As the internuclear distance is varied away from $R^*$,
this balance is progressively lost and the two branches 
exchange their molecular and photonic characters.

\section{Hybrid Qubit--Qumode Quantum Phase Estimation}
\label{sec:hybrid_qpe}

Having established the cavity QED framework, we now turn to the question
of how to resolve the polaritonic Rabi splitting $\Omega_R$ on a
quantum computer. To this end, we adapt the single-qumode QPE algorithm
introduced by Liu and co-workers~\cite{liu2016powerqumode} to the
\textit{ab initio} polaritonic problem. We first describe how such a
molecule--cavity system is encoded on hybrid qubit--qumode registers,
together with the ideal QPE protocol illustrated in Fig.~\ref{fig:story}.
We then discuss the spectral resolution required to distinguish the two
polaritonic energies, and the measurement strategies used to estimate
$\Omega_R$ from the ancilla readout.

\subsection{Registers and Phase Estimation Protocol}
\label{sec:mapping}
As illustrated in Fig.~\ref{fig:story}, the QPE protocol relies on two quantum registers: a physical register describing the
coupled light--matter system, and an ancillary register used to probe its
spectrum.
The ancillary register consists of a single
qumode, whose quadratures convert the energy-dependent phases accumulated
by the system into a measurable distribution.
For the physical register, we choose to follow the hybrid encoding
strategy previously introduced for polaritonic quantum chemistry by some
of the present authors~\cite{chiari2025abinitio}.
In this approach, the electronic degrees of freedom are encoded on
$N_{\mathrm{qubits}}$ qubits ({\em i.e.} the number of spin-orbitals) through a
one-to-one mapping between the occupation of each spin-orbital ($n_i \in \lbrace 0, 1 \rbrace
$) and the
computational state of the corresponding qubit.
The fermionic operators of Eq.~\eqref{eq:molecular_hamiltonian} are then
expressed in terms of Pauli operators using the Jordan--Wigner
transformation
\begin{equation}
\hat a_j^\dagger
\mapsto
\Big(\bigotimes_{l<j}\hat Z_l\Big)\otimes\frac{\hat X_j-\rmi\hat Y_j}{2} \ ,
\label{eq:jordan_wigner}
\end{equation}
where $j\equiv(p,\sigma)$ labels the spin-orbitals for a given ordering.
The cavity mode, on the other hand, is directly encoded on a qumode, with a
one-to-one correspondence between photonic Fock states,
$|n\rangle_{\mathrm{cav}}\mapsto|n\rangle_{\mathrm{qumode}}$, such that the bosonic operators
$\hat b_{\mathrm{cav}}^{(\dagger)}$ act natively on the qumode without
requiring any additional mapping.
The full algorithmic register is thus composed of $N_{\mathrm{qubits}}$
electronic qubits and two distinct qumodes: one representing the cavity
mode, and one dedicated to the phase estimation, with creation
(annihilation) operator $\hat b_{\mathrm{anc}}^\dagger$
($\hat b_{\mathrm{anc}}$).
For each qumode labelled m $\in\{\mathrm{cav},\mathrm{anc}\}$, we introduce the
number operator $\hat n_{\rm m}=\hat b_{\rm m}^\dagger\hat b_{\rm m}$ and the
position and momentum quadratures
\begin{equation}
\hat x_{\rm m}=\frac{\hat b_{\rm m}+\hat b_{\rm m}^\dagger}{\sqrt2} \qcomma
 \text{ and } \ 
\hat p_{\rm m}=-\rmi\,\frac{\hat b_{\rm m}-\hat b_{\rm m}^\dagger}{\sqrt2} \ ,
\label{eq:quadratures}
\end{equation}
such that $[\hat x_{\rm m},\hat p_{\rm m}]=\rmi$.
In the following, $\hat x_{\mathrm{cav}}$, $\hat p_{\mathrm{cav}}$ and
$\hat n_{\mathrm{cav}}$ thus refer to the cavity mode, while
$\hat x_{\mathrm{anc}}$, $\hat p_{\mathrm{anc}}$ and $\hat n_{\mathrm{anc}}$
refer to the ancillary mode.

Let us now consider an arbitrary state of the physical register, expanded in
the basis of polaritonic eigenstates (see Eq.~\eqref{eq:polaritonic_eigenproblem}),
\begin{equation}
|\psi\rangle
=
\sum_k \psi_k|\Psi_k\rangle \qcomma
\text{ with }
\sum_k|\psi_k|^2=1 \ .
\label{eq:QPE_initial_state}
\end{equation}
Under the Pauli--Fierz Hamiltonian given in Eq.~\eqref{eq:PF_Hamiltonian}, this state will be time-evolved such that
\begin{equation}
|\psi(t)\rangle
=
e^{-\rmi t\hat H}|\psi\rangle
=
\sum_k
\psi_k e^{-\rmi E_kt}|\Psi_k\rangle \ .
\label{eq:physical_time_evolution}
\end{equation}
As readily seen in Eq.~\eqref{eq:physical_time_evolution}, each spectral
component accumulates a phase proportional to its own eigenenergy~$E_k$.
The goal of the QPE protocol is precisely to read out these energies
by means of a phase kick-back technique~\cite{nielsen2010chap5.2}.

To proceed, the physical register is coupled to the ancillary qumode
through a quantum circuit implementing the following unitary operation (see Fig.~\ref{fig:story})
\begin{equation}
\hat U(\theta)
=
\exp\left(
\rmi\theta\,
\hat x_{\mathrm{anc}}\otimes\hat H
\right) \ ,
\label{eq:QPE_unitary}
\end{equation}
where $\theta>0$ is a controllable ``pseudo-time'' parameter mimicking the role of time with $t=-\theta x_\text{anc}$ for any given value $x_\text{anc}$ of the ancillary position quadrature, and $\hat H$ is the Pauli-Fierz Hamiltonian (given in Eq.~\eqref{eq:PF_Hamiltonian}) which acts on
the entire physical register encoding both the electronic and photonic
degrees of freedom.
The working principle of the protocol becomes clear when $\hat U(\theta)$
acts on a polaritonic eigenstate $|\Psi_k\rangle$.
In this case, the operation reduces to
$\exp(\rmi\theta E_k\hat x_{\mathrm{anc}})$ on the ancillary register,
which simply shifts its momentum quadrature by $\theta E_k$. In other
words, the polaritonic eigenvalues are directly imprinted on the
momentum of the ancilla, and can thus be accessed by measuring
$\hat p_{\mathrm{anc}}$, for instance via balanced homodyne detection
(see Appendix~\ref{app:homodyne}). Each measured momentum
$p_{\mathrm{anc}}$ then provides an energy value
$E = p_{\mathrm{anc}}/\theta$, and repeating the protocol samples the
corresponding probability density $P(E)$. 

As discussed in Sec.~\ref{sec:spectral_resolution}, 
the precision with which the system's eigenenergies can be retrieved from this energy distribution is set by the initial momentum spread of the ancilla.
More precisely, considering first an ancilla prepared
in the vacuum state $\ket{0}_\text{anc}$, this probability density reads (see
Appendix~\ref{app:proof_qpe})
\begin{equation}\label{eq:QPE_probability_coherent}
    P(E) = \frac{\theta}{\sqrt{\pi}} \sum_k \abs{\psi_k}^2
    \rme^{ - \theta^2 \pqty{E - E_k}^2 } \ ,
\end{equation}
which is a mixture of Gaussian contributions centered on the
polaritonic eigenenergies $E_k$, with an integrated weight
$|\psi_k|^2$ (as defined in Eq.~\eqref{eq:QPE_initial_state}) and
a standard deviation $1/(\sqrt{2}\theta)$.

Interestingly, these spectral peaks can be further narrowed by reducing the initial
momentum spread of the ancilla below the vacuum level, {\em i.e.} by
preparing it in a momentum-squeezed vacuum state 
\begin{equation}
|r,0\rangle_{\mathrm{anc}}
=
\exp\left[
\frac{r}{2}
\left(
\hat b_{\mathrm{anc}}^{\dagger 2}
-
\hat b_{\mathrm{anc}}^2
\right)
\right]
|0\rangle_{\mathrm{anc}} \ ,
\label{eq:ancilla_squeezed_state}
\end{equation}
where $r\geq0$ is the squeezing parameter.
With this convention, the initial momentum variance is reduced from $1/2$
to $\rme^{-2r}/2$.
The energy distribution $P(E)$ then retains the same Gaussian-mixture structure
\begin{equation}
P(E)
=
\frac{1}{\sqrt{2\pi}\sigma}
\sum_k|\psi_k|^2
\exp\left[
-\frac{(E-E_k)^2}{2\sigma^2}
\right] \ ,
\label{eq:QPE_probability_squeezed}
\end{equation}
but with a standard deviation now given by
\begin{equation}
\sigma
=
\big(\sqrt{2}\,\theta \rme^{r}\big)^{-1} \ .
\label{eq:QPE_spectral_width}
\end{equation}
The spectral width is thus jointly controlled by two parameters: the
pseudo-time parameter $\theta$ and the initial squeezing $r$ of the
ancilla.
In superconducting circuits, squeezed vacuum states have been prepared in
microwave cavities with $\rme^{r} \simeq 3.6$ ($r \simeq 1.28$) by
Eickbusch and co-workers~\cite{eickbusch2022fast}, using a transmon
ancilla, and more recently with $\rme^{r} \simeq 5.4$ ($r \simeq 1.68$)
by Cai and co-workers~\cite{cai2025quantum}, using Trotterized displacements of
a weakly nonlinear Kerr oscillator. The latter value is comparable to
the $\rme^{r} \simeq 5.6$ ($r \simeq 1.73$) reached by Vahlbruch and
co-workers~\cite{Vahlbruch2016} in the optical domain. According to
Eq.~\eqref{eq:QPE_spectral_width}, such values narrow the spectral peaks
by a factor of about four to six compared with a vacuum ancilla at the
same pseudo-time. In the numerical simulations of
Sec.~\ref{sec:emulation}, we use these experimental values to guide our
choice of the squeezing parameter~$r$.

To conclude on the QPE protocol, note that the ancillary measurement does not only provide an energy
estimate, but it may also act on the physical register as an energy filter.
For a squeezed-vacuum input, the state of the system conditioned on an
energy outcome $E$ reads
\begin{equation}
|\psi_{E}\rangle
\propto
\sum_k
\psi_k
\exp\left[
-\frac{(E-E_k)^2}{4\sigma^2}
\right]
|\Psi_k\rangle \ .
\label{eq:QPE_conditional_state}
\end{equation}
When the measurement resolves an isolated spectral contribution, the
corresponding eigenstate is thus preferentially selected (see also
Ref.~\cite{bell2025codesigning} for a related use of an ancillary qumode as
a Gaussian spectral filter).
As a consequence, the QPE protocol can also give access to excited
polaritonic states for further characterization, provided that
\textit{(i)} they have a sufficient overlap with the initial state, and
\textit{(ii)} they can be distinguished from neighboring levels.
In the case of the avoided crossing considered here, the ratio between $\sigma$ and
$\Omega_R$ therefore governs both the separation of the two polaritonic
branches in the energy distribution and the selection of the
corresponding excited states $|\Psi_1\rangle$ and $|\Psi_2\rangle$.

\subsection{Spectral Resolution of the Rabi Splitting and Measurement Strategies}
\label{sec:spectral_resolution}

\begin{figure}[t]
    \centering
    \includegraphics[width=8cm]{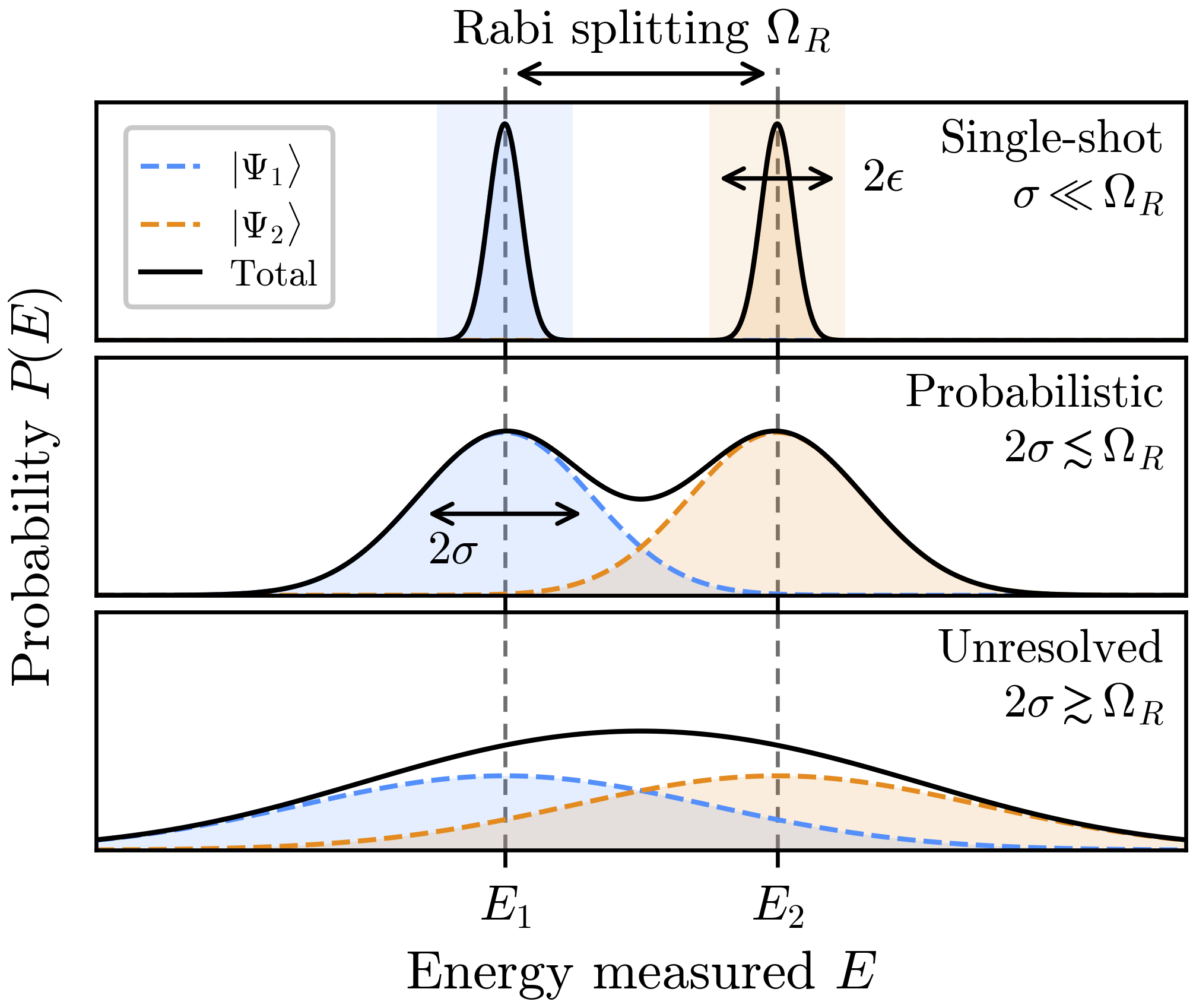}
    \caption{Schematic energy distribution $P(E)$ of Eq.~\eqref{eq:QPE_probability_squeezed} for two equally populated polaritonic branches separated by the Rabi splitting $\Omega_R$, for increasing spectral widths $\sigma$ (from top to bottom).
    Top: for $\sigma\ll\Omega_R$, each single measurement falls within the accuracy window $\pm\varepsilon$ of one branch with near-unit probability (deterministic single-shot strategy).
    Middle: for $2\sigma\lesssim\Omega_R$ (see Eq.~\eqref{eq:resolution_criterion}), two maxima remain, and the energies can be extracted by fitting the statistics of repeated measurements (probabilistic well-resolved strategy).
    Bottom: for $2\sigma\gtrsim\Omega_R$, the two contributions merge into a single peak. At this resolution, changing the initial state to measure the two peaks independently is the only way to obtain $\Omega_R$ accurately (probabilistic well-prepared strategy). 
    }
    \label{fig:measurement_strategies}
\end{figure}

As discussed above, each run of the QPE protocol returns an energy sampled
from the Gaussian mixture of Eq.~\eqref{eq:QPE_probability_squeezed}. To extract the Rabi splitting from such samples, two distinct aspects have to be considered.
On one hand, the {\em statistical precision} is the accuracy to which the energy of a given contribution can be estimated. On the other hand, the {\em spectral resolution} is the ability to separate the contributions of $\ket{\Psi_1}$ and $\ket{\Psi_2}$ in the measured distribution (and thus to filter the corresponding eigenstates).
In the extraction of $\Omega_R$, achieving some desired statistical precision is a goal that can be pursued through different measurement strategies discussed in this section and illustrated in Fig.~\ref{fig:measurement_strategies}. The spectral resolution, however, is a resource governed by the spectral width $\sigma$ introduced in Eq.~\eqref{eq:QPE_spectral_width} and controlled by the user: high resolutions are more difficult to reach, but low resolutions require more measurements and more foreknowledge of the initial state to attain the desired precision.
Three main strategies can then be identified for the extraction of $\Omega_R$: \textit{(i)} a \textit{deterministic ``single-shot'' strategy}, in which very high resolution allows a single measurement to reach the targeted accuracy, \textit{(ii)} a \textit{well-resolved probabilistic strategy}, in which the resolution is tuned so that all energies can be extracted from the statistics of repeated measurements, and \textit{(iii)} a \textit{well-prepared probabilistic strategy} in which very low resolution is compensated by a very good initial state preparation. 
In the following, we will discuss each of these three approaches. The corresponding statistical precisions are computed in Appendix~\ref{app:statistics} and summarized in Table~\ref{tab:measurement_regimes}.

\vspace{0.2cm}
\noindent  \textbf{\textit{Deterministic ``single-shot'' strategy.}}
In a first strategy, we require each individual measurement to be deterministic, {\em i.e.} to provide an energy within a targeted accuracy $\varepsilon$ with near-unit probability, without any averaging or fitting.
For an initial eigenstate $\ket{\psi}=\ket{\Psi_k}$, the probability 
to measure on the ancillary qumode a value $E$ that is $\varepsilon$-close to the true eigenenergy $E_k$ is
\begin{equation}
\Pr\pqty{|E-E_k|\leq\varepsilon}
=
\erf\pqty{ \frac{\varepsilon}{\sqrt{2}\sigma} }
=
\erf\pqty{ \varepsilon\theta \rme^r }
\label{eq:QPE_success_probability}
\end{equation}
which approaches unity for $\sigma \ll \varepsilon/\sqrt{2}$ or equivalently $\varepsilon\theta \rme^r\gg1$.
To be precise, a failure probability below $\delta$ is guaranteed as soon as $\varepsilon\theta \rme^r\geq\erf^{-1}(1-\delta)$.
For an initial superposition, each eigenvalue $E_k$ has a probability $|\psi_k|^2$ to be measured (as in standard qubit-based QPE), such that extracting $\Omega_R$ still requires a few shots, until both polaritonic branches have been observed.
In this deterministic regime, resolution and precision are the same since to discriminate between the two polaritonic branches, one only needs to set the precision as $\varepsilon<\Omega_R/2$, which means $\sigma \ll \Omega_R$. As illustrated in the top panel of Fig.~\ref{fig:measurement_strategies}, each spectral peak is then fully contained within its own accuracy window.
The eigenenergy estimates for $E_1$ and $E_2$ can be assumed to be independent, so their variances add up, providing a standard deviation of $\sqrt{2}\sigma$ on the estimation of $\Omega_R$.
This regime is thus obtained for high values of $\theta\rme^r$, which means deep circuits (as we will see in Sec.~\ref{sec:gate_cost}) and/or high squeezing. In return, each measurement provides both a reliable energy and, following Eq.~\eqref{eq:QPE_conditional_state}, a filtered polaritonic eigenstate.

\vspace{0.2cm}
\noindent \textbf{\textit{Well-resolved probabilistic strategy.}}
It may not be technically possible or desirable to go to such a high-resolution regime. We can then turn to another strategy, which consists in repeating the preparation and measurement steps $M$ times, and in fitting the resulting distribution with a mixture of Gaussians of width $\sigma$, as in the middle panel of Fig.~\ref{fig:measurement_strategies}. The fitted centers then provide estimates of $E_1$ and $E_2$, while the integrated weights give access to the initial populations $|\psi_k|^2$.

In this regime, the resolution is directly given by the spectral width $\sigma$. Indeed, for $2\sigma \gtrsim \Omega_R$, the peaks merge into a single broad lobe and it becomes impossible to correctly fit the measurement data (bottom panel of Fig.~\ref{fig:measurement_strategies}), whereas for
\begin{equation}
2\sigma \lesssim \Omega_R 
\quad\Longleftrightarrow\quad
\theta \rme^{r} \gtrsim \frac{\sqrt{2}}{\Omega_R} \ ,
\label{eq:resolution_criterion}
\end{equation}
two distinct peaks emerge that can be fitted (middle panel  of Fig.~\ref{fig:measurement_strategies}). For unequal weights ({\em i.e.} $|\psi_1|^2\neq|\psi_2|^2$), the threshold is shifted toward larger separations, as the weaker contribution is progressively absorbed in the tail of the dominant one.

The precision of the fit now depends both on the fitting method and on the value of $\sigma$: even without going to the deterministic regime, a better resolution means a better fit. For $6\sigma \lesssim \Omega_R$, the two peaks can even be independently fitted. In this case, only a fraction $|\psi_k|^2$ of the measurements contributes to the $k$th peak, so its mean is estimated with a standard error
$\mathrm{SE}(E_k)\simeq\sigma/\sqrt{M|\psi_k|^2}$.
Then, the probability of the estimated $E_k$ to be $\varepsilon$-close to its true value reads 
\begin{equation}
    \erf\pqty{ \frac{\varepsilon}{\sqrt{2}\,\mathrm{SE}(E_k)} }
    =
    \erf\pqty{ \varepsilon\theta\rme^r\abs{\psi_k}\sqrt{M} } \ ,
\end{equation}
and a failure probability below $\delta$ is guaranteed as soon as $\varepsilon\theta\rme^r\abs{\psi_k}\sqrt{M} \geq \erf^{-1}(1-\delta)$.
The Rabi splitting being obtained from two independent estimates, their variances add up, such that
\begin{equation}
    \mathrm{SE}(\Omega_R)
    \simeq
    \frac{\sigma}{\sqrt{M}}
    \sqrt{\frac{1}{|\psi_1|^2}+\frac{1}{|\psi_2|^2}} \ ,
\label{eq:QPE_splitting_precision}
\end{equation}
which reduces to $2\sigma/\sqrt M$ for equal weights.
In contrast to the deterministic case, here the Rabi splitting can be estimated with a precision much better than the spectral width itself, the probabilistic strategy replacing circuit depth (high $\theta$, low $M$) by repetitions (high $M$, low $\theta$).
Note also that a high statistical precision does not guarantee
efficient filtering of the eigenstates, which still requires
well-separated peaks.

\pagebreak 

\vspace{0.2cm}
\noindent  \textbf{\textit{Well-prepared probabilistic strategy.}}
By acting on the initial state rather than on the resolution, one can measure $\Omega_R$ even in the unresolved regime $2\sigma \gtrsim \Omega_R$. Preparing the physical register so as to favor one polaritonic branch ({\em e.g.} starting from the approximate superpositions of Eq.~\eqref{eq:two_level_polaritons}) allows each energy to be estimated from a single dominant Gaussian at the price of a systematic bias proportional to the residual weight on the other branch.
Assuming each initial state has been prepared in a state close enough to each eigenstate, then we only have to fit one Gaussian at a time, and the standard error on the Rabi splitting is
\begin{equation}
    \mathrm{SE}(\Omega_R) \simeq \frac{2\sigma}{\sqrt{M}} \ .
    \label{eq:SE_well_prepared}
\end{equation}

\begin{table}[!t]
\begin{ruledtabular}
    \centering
    \renewcommand{\arraystretch}{2}
    \begin{tabular}{ccc}
    
        Deterministic & Well-resolved & Well-prepared \\ \hline

        $\sigma \ll \Omega_R$ & $2\sigma \lesssim \Omega_R$ & $2\sigma \gtrsim \Omega_R$ \\

        $\varepsilon \simeq 3\sigma$ & $\displaystyle \varepsilon \gtrsim 3\sigma / \abs{\psi_k}\sqrt{M}$ & $\varepsilon \simeq 3\sigma/\sqrt{M}$ \\

        $\varepsilon_R \simeq 3\sqrt{2}\sigma$ & $\displaystyle \varepsilon_R \gtrsim 3\sigma \sqrt{ \frac{\abs{\psi_1}^{-2} + \abs{\psi_2}^{-2}}{M} }$ & $\varepsilon_R \simeq 6\sigma/\sqrt{M}$
        
    \end{tabular}
    \caption{
    Comparison of the three main measurement strategies of the energies $E_k$ and the Rabi splitting
    $\Omega_R$. They are defined by the spectral width
    $\sigma = (\sqrt{2}\theta\rme^r)^{-1}$, which is chosen according to the
    targeted accuracies on $E_k$ and $\Omega_R$, denoted $\varepsilon$ and $\varepsilon_R$ respectively, and to the total number of
    measurements $M$ to obtain one or both eigenenergies respectively. The targeted accuracies are computed (in Appendix~\ref{app:statistics}) from the standard errors on $\Omega_R$ for 99.7\% confidence intervals. 
    The precision of the well-resolved regime depends on the quality of the
    two-Gaussian fit, and the lower bound is reached when the two peaks are
    sufficiently separated for their means to be estimated independently.
    }
    \label{tab:measurement_regimes}
\end{ruledtabular}
\end{table}

Overall, going from the deterministic to the probabilistic strategy, the constraint on the spectral width is relaxed, while the resources are shifted from the circuit depth (for high pseudo-time, see Sec.~\ref{sec:gate_cost}) to the initial state preparation and the number of measurements (see Eqs.~\eqref{eq:QPE_splitting_precision}-\eqref{eq:SE_well_prepared}).

To conclude this discussion of the measurement strategies, note that the trade-off between circuit depth, number of repetitions and initial-state overlap underlying them is a recurrent theme of statistical and early fault-tolerant phase estimation with qubit ancillas~\cite{obrien2019qpe,dutkiewicz2022heisenberg,lin2022heisenberg,ding2023even,wang2023quantum}. Building on the single-qumode analysis of Liu {\em et al.}~\cite{liu2016powerqumode}, we make this trade-off explicit here for the extraction of a spectral gap, for which all three strategies are governed by the single parameter $\theta \rme^{r}$ through the spectral width $\sigma$. Squeezing thus acts as a resource interchangeable with circuit depth (see Sec.~\ref{sec:gate_cost}). Each of these strategies will finally be illustrated in Sec.~\ref{sec:emulation} when benchmarking our hybrid circuit on H$_2$ in an optical cavity.

\begin{table*}[!t]
\begin{ruledtabular}
    \centering
    \renewcommand{\arraystretch}{1.5}
    \begin{tabular}{ccc}
    
        Symbol & Definition & Name (Exp. Ref.) \\ \hline

        \multicolumn{3}{l}{\bf Qubit gates} \\ \hline

        $\hat{R}^\sigma (\varphi)$ & $\exp(-\rmi \varphi \hat{\sigma}/2)$ & Rotation ($\sigma = X, Y, Z$) \\

        $\wideop{CX}_{i,j}$ & $\ketbra{0}_i \otimes \bbI_j + \ketbra{1}_i \otimes \hat{X}_j$ & CNOT \\ \hline
        
        \multicolumn{3}{l}{\bf Qumode gates} \\ \hline
        
        $\hat{D} (\xi)$ & $\exp( \xi  b^\dag - \xi^\ast b )$ & Displacement~\cite{Wang2020Squeezing}  \\
        
        $\hat{R} (\varphi)$ & $\exp( \rmi \varphi  b^\dag b )$ & Rotation \cite{sivak2023real} \\
        
        $\hat{S} (\xi)$ & $\exp( \frac{1}{2} (\xi b^{\dag2} - \xi^\ast  b^2) )$ & Squeezing \cite{Wang2020Squeezing,eriksson2024universal,cai2025quantum}  \\

        $\hat{V} (\gamma)$ & $\exp(\rmi \gamma \hat{x}^3)$ & Cubic Phase \cite{eriksson2024universal,fontaine2026constructing} \\
        
        $\wideop{BS}_{\mu,\nu} (\xi)$ & $\exp( \xi b_\mu^\dag b_\nu - \xi^\ast b_\mu b_\nu^\dag)$ & Beamsplitter \cite{lu2023high, chapman2023high} \\ \hline
                
        \multicolumn{3}{l}{{\bf Hybrid gate}} \\ \hline
        
        $\wideop{CD}_{\mu,i} (\xi)$ & $\exp( (\xi  b_\mu^\dag - \xi^\ast b_\mu) \otimes \hat{Z}_i )$ & Conditional Displacement \cite{campagne2020quantum,eickbusch2022fast,diringer2024conditional,kikura2026singleshot}
        
    \end{tabular}
    \caption{Elementary gates considered in this work. $\xi\in\bbC$, $\varphi\in\fointrv{0}{2\pi}$, $\gamma \in \bbR$. $\mu,\nu$ are qumode indices, $i,j$ are qubit indices.}
    \label{tab:gates}
\end{ruledtabular}
\end{table*}

\subsection{Circuit Decomposition of the Controlled Pauli--Fierz Evolution}
\label{sec:gate_decomposition}

Implementing the QPE protocol requires decomposing the controlled
evolution of Eq.~\eqref{eq:QPE_unitary} into elementary qubit--qumode
gates. In the original single-qumode QPE proposed by Liu and
co-workers~\cite{liu2016powerqumode} (developed outside the context of
cavity QED), such a qumode-controlled evolution was simply assumed to be
 a global operation. Going beyond this strong assumption,
we decompose the Pauli--Fierz Hamiltonian as a linear combination of
simpler terms, $\hat{H}=\sum_k c_k\hat{h}_k$, and approximate the
controlled operation using a first-order Trotter
formula~\cite{childs2021trotter},
\begin{equation}
    \hat U(\theta)
    \simeq
    \pqty{ \prod_k \exp(\rmi \theta_k\, \hat{x}_{\rm anc} \otimes \hat{h}_k) }^N ,
    \label{eq:trotter_expansion}
\end{equation}
where $N = \theta/\Delta\theta$ is the number of Trotter steps, and
$\theta_k = c_k\,\Delta\theta$ is the parameter of the $k$th gate.
Note that the terms $\hat h_k$ are chosen such that each gate of
Eq.~\eqref{eq:trotter_expansion} can be implemented exactly (as
detailed hereafter), non-commuting contributions of a given term of the
Pauli--Fierz Hamiltonian being treated as distinct $\hat h_k$. The
error associated with this first-order product formula, and its
dependence on the squeezing of the ancilla, are discussed in
Appendix~\ref{app:resource_scaling}.

From a practical point of view, implementing Eq.~\eqref{eq:trotter_expansion} amounts to finding operators $\Bqty*{\hat{h}_k}$ such that each gate $\exponential(\rmi \theta_k\,  \hat{x}_{\rm anc}  \otimes \hat{h}_k)$ is either native or can be easily decomposed into qubit--qumode native gates.
Since the set of native gates depends on the hardware, we consider in this
work a set of {\em elementary} gates, listed in Table~\ref{tab:gates},
which are available on current hybrid qubit--qumode platforms, either
natively or through standard compilation~\cite{liu2026hybrid,crane2026hybrid}.
These gates thus constitute the primitives of our computational model,
whose physical implementation cost is not evaluated here.

Interestingly, the three contributions of the Pauli--Fierz Hamiltonian can each be compiled following an analogous strategy. 
First, we identify a ``seed'' gate, denoted $\hat{A}$, which acts on a single qubit or qumode. The set of all possible seed gates is determined by the elementary operations we need in our computational model: qubit rotations encode fermionic ladder operators~\cite{somma2002simulating}, qumode displacements encode quadrature translations, qumode rotations are needed for Fourier transforms, squeezing completes universal Gaussian control, and cubic phase gates are our non-Gaussian resource~\cite{lloyd1999quantumcomputation,weedbrook2012gaussian}.
Then, this seed gate is extended to another qubit or qumode by conjugating it with an entangling gate $\exponential(\hat{B})$ under Campbell's identity (see {\em e.g.} Prop.~3.35 in Ref.~\cite{hall2015lie:chap3.5}):
\begin{equation}\label{eq:campbell}
    \rme^{\hat{B}} \hat{A} \rme^{-\hat{B}} = \hat{A} + \sum_{n=1}^\infty \frac{1}{n!} \comm{\hat{B}}{ \dots \comm{\hat{B}}{\hat{A}} } \ ,
\end{equation}
where the $n$th term contains $n$ commutators.
The CNOT operations extend single-qubit to two-qubit gates, beamsplitters extend single-qumode to two-qumode gates, and entangling qubit-qumode gates are formed by acting with conditional displacements.
In the following, we detail this strategy on the molecular, cavity and light--matter interaction terms of the Pauli--Fierz Hamiltonian (Eq.~\eqref{eq:PF_Hamiltonian}), before evaluating the resulting gate cost of the circuit.

\subsubsection{Molecular Hamiltonian}
\label{subsec:fermionic_circuit}

The cavity-dressed molecular Hamiltonian $\widetilde H_{\mathrm{mol}}$ only
acts on the electronic degrees of freedom encoded in the qubit register.
Using the Jordan--Wigner transformation introduced in
Sec.~\ref{sec:mapping}, it is mapped onto a linear
combination of Pauli strings,
$\widetilde H_{\mathrm{mol}}=\sum_k c_k\hat P_k$, where each $\hat P_k$ is a
tensor product of $\hat X$, $\hat Y$, $\hat Z$ and $\bbI$
operators acting on the $N_{\mathrm{qubits}}$ qubits.
Since the two-electron part involves products of four ladder operators,
the number of Pauli strings scales as $\mathcal O(N_{\mathrm{qubits}}^4)$.
Each Trotter step is thus a product of the gates
$\exponential(\rmi\theta_k\,\hat x_{\mathrm{anc}}\otimes\hat P_k)$.

\begin{figure}[!t]
    \centering
    \begin{quantikz}[wire types={b,q,q},row sep={1.1cm,between origins}]
    & \gate[3]{\rme^{\rmi\theta_k\,\hat x_{\mathrm{anc}}\otimes\hat Z_1\otimes\hat Z_2}} & \\
    & & \\
    & &
    \end{quantikz}
    \ = \
    \begin{quantikz}[wire types={b,q,q},row sep={1.1cm,between origins}]
    & & \gate{D \pqty{\frac{\rmi\theta_k}{\sqrt{2}}}} \wire[d][2]{q} & & \\
    & \ctrl{1} & & \ctrl{1} & \\
    & \targ{} & \gate{Z} & \targ{} &
    \end{quantikz}
    \caption{Exact decomposition of $\exp(\rmi\theta_k\,\hat x_{\mathrm{anc}} \otimes \hat Z_1 \otimes \hat Z_2)$ using a displacement conditioned on the two-qubit parity, as explained in Sec.~\ref{subsec:fermionic_circuit}.}
    \label{fig:fermionic_circuit}
\end{figure}
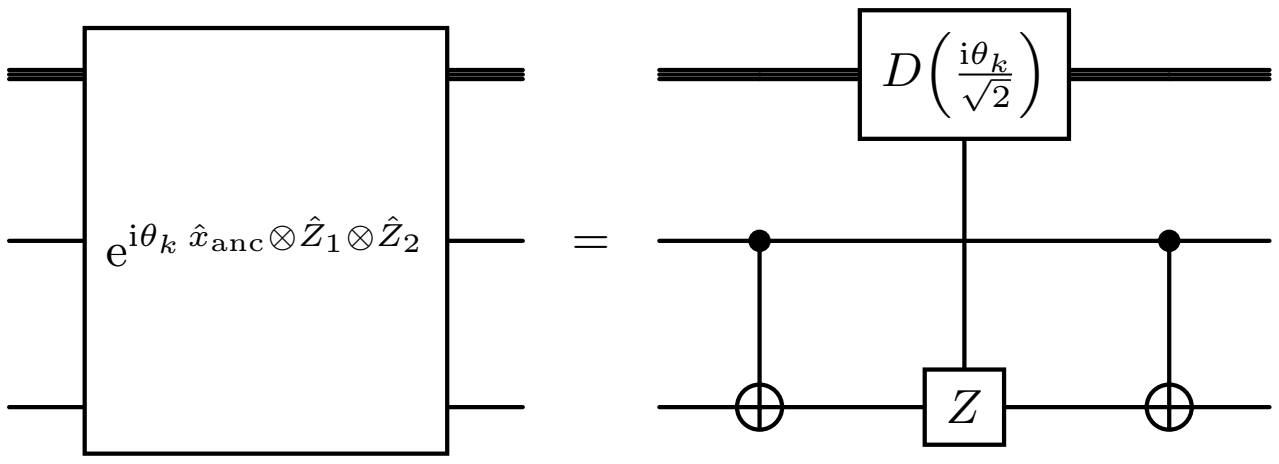

In this case, the seed gate is simply a conditional displacement of the
ancilla,
\begin{equation}
\begin{aligned}
\exp(\rmi\theta_k\,\hat x_{\mathrm{anc}}\otimes\hat Z)
&=
\exp[\frac{\rmi\theta_k}{\sqrt2}\left(\hat b_{\mathrm{anc}}^\dagger+\hat b_{\mathrm{anc}}\right)\otimes\hat Z]
\\
&=
\widehat{\mathrm{CD}}_\text{anc} \pqty{ \frac{\rmi\theta_k}{\sqrt2} } \ .
\end{aligned}
\label{eq:seed_mol}
\end{equation}
Additional $\hat Z$ operators are then appended by conjugation with CNOT gates, such that (see Fig.~\ref{fig:fermionic_circuit})
\begin{multline}
    \exp(\rmi\theta_k\,\hat x_{\mathrm{anc}}\otimes\hat Z_1 \otimes \hat Z_2)
\\
= \widehat{\mathrm{CX}}_{1,2}\,
\exp(\rmi\theta_k\,\hat x_{\mathrm{anc}}\otimes\hat Z_2)\,
\widehat{\mathrm{CX}}_{1,2} \ ,
\label{eq:CX_extension}
\end{multline}
and each $\hat Z$ is finally turned into $\hat X$ or $\hat Y$ using the
standard basis changes
$\hat R^{Y}(\pi/2)\,\hat Z\,\hat R^{Y}(\pi/2)^\dagger=\hat X$ and
$\hat R^{X}(-\pi/2)\,\hat Z\,\hat R^{X}(-\pi/2)^\dagger=\hat Y$.
A Pauli string acting on $N_{\mathrm{qubits}}$ qubits thus requires at most
$2N_{\mathrm{qubits}}-1$ entangling gates (CNOT and conditional
displacements), which leads to $\mathcal O(N_{\mathrm{qubits}}^5)$
entangling gates per Trotter step.
Note that such Pauli-string-controlled displacements of an ancillary qumode were also used in Ref.~\cite{bell2025codesigning} to implement spectral filters on hybrid oscillator--qubit processors.

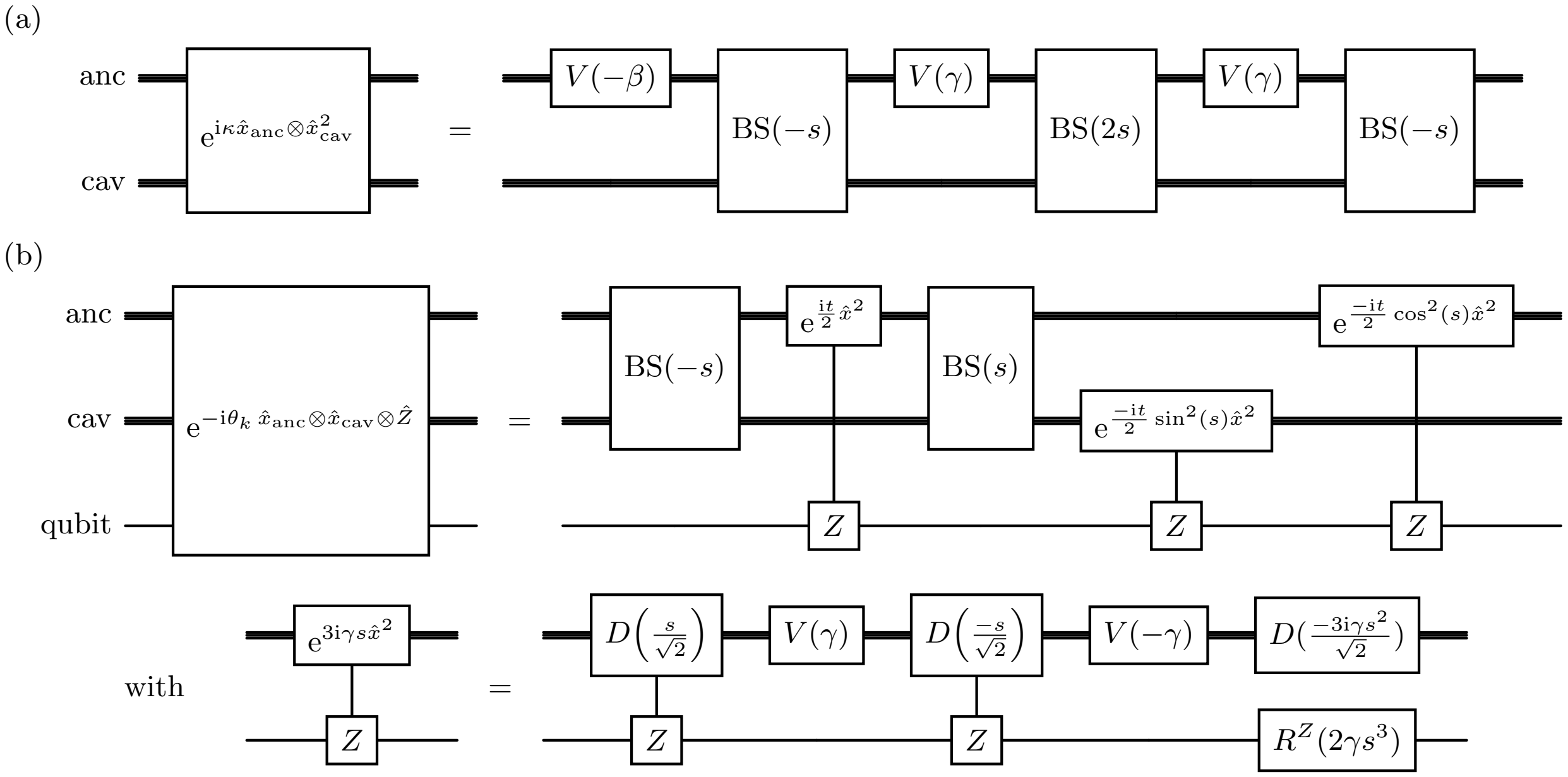
\begin{figure*}[!ht]
    \raggedright\hspace{0.5cm} (a) \\
    \centering
    \begin{quantikz}[wire types={b,b},row sep={1.1cm,between origins}]
    \lstick{anc} & \gate[2]{\rme^{\rmi\kappa\hat x_{\mathrm{anc}}\otimes\hat x_{\mathrm{cav}}^2}} & \\
    \lstick{cav} & &
    \end{quantikz}
    \ = \
    \begin{quantikz}[wire types={b,b},row sep={1.1cm,between origins}]
    & \gate{V (-\beta)} &  \gate[2]{{\rm BS} (-s)} & \gate{V (\gamma)} & \gate[2]{{\rm BS} (2s)} & \gate{V (\gamma)} & \gate[2]{{\rm BS} (-s)} & \\
    & & & & & & &
    \end{quantikz} \\
    \vspace{0.5em}
    \raggedright\hspace{0.5cm} (b) \\
    \centering
    \begin{quantikz}[wire types={b,b,q},row sep={1.1cm,between origins}]
    \lstick{anc} & \gate[3]{\rme^{-\rmi \theta_k\,\hat x_{\mathrm{anc}}\otimes\hat x_{\mathrm{cav}}\otimes\hat Z}} & \\
    \lstick{cav} & & \\
    \lstick{qubit} & &
    \end{quantikz}
    \ = \
    \begin{quantikz}[wire types={b,b,q},row sep={1.1cm,between origins}]
     & \gate[2]{{\rm BS} (-s)} & \gate{\rme^{\frac{\rmi t}{2} \hat{x}^2}} \wire[d][2]{q} & \gate[2]{{\rm BS} (s)} & & \gate{\rme^{\frac{-\rmi t}{2} \cos^2(s) \hat{x}^2}} \wire[d][2]{q} & \\
    & & & & \gate{\rme^{\frac{-\rmi t}{2} \sin^2(s) \hat{x}^2}} \wire[d][1]{q} & & \\
    & & \gate{Z} & & \gate{Z} & \gate{Z} &
    \end{quantikz} \\
    \vspace{0.5em}
    with \hspace{1em}
    \begin{quantikz}[wire types={b,q},row sep={1.1cm,between origins}]
    & \gate{\rme^{3\rmi\gamma s \hat{x}^2}} \wire[d][1]{q} & \\
     & \gate{Z} &
    \end{quantikz}
    \ = \
    \begin{quantikz}[wire types={b,q},row sep={1.1cm,between origins}]
    & \gate{D \pqty{\frac{s}{\sqrt{2}}}} \wire[d][1]{q} & \gate{V (\gamma)} & \gate{D \pqty{\frac{-s}{\sqrt{2}}}} \wire[d][1]{q} & \gate{V (-\gamma)} & \gate{D (\frac{-3\rmi\gamma s^2}{\sqrt{2}})} & \\
    & \gate{Z} & & \gate{Z} & & \gate{R^Z (2\gamma s^3)} &
    \end{quantikz} \\
    \caption{(a) Exact decomposition of $\exponential(\rmi\kappa\,\hat x_{\mathrm{anc}}\otimes\hat x_{\mathrm{cav}}^2)$ given in Eq.~\eqref{eq:cubic_QND}, with $\kappa=6\gamma\cos(s)\sin^2(s)$ and $\beta=2\gamma\cos^3(s)$. Qumode rotation gates can be used to Fourier-transform it to $\exponential(\rmi\kappa\,\hat x_{\mathrm{anc}}\otimes\hat p_{\mathrm{cav}}^2)$.
    (b) Exact decomposition of $\exponential(-\rmi \theta_k\,\hat x_{\mathrm{anc}}\otimes\hat x_{\mathrm{cav}}\otimes\hat Z)$ given in Eqs.~\eqref{eq:seed_int}-\eqref{eq:conditional_quadratic}, with $\theta_k=t\cos(s)\sin(s)$.}
    \label{fig:bosonic_circuits}
\end{figure*}

\subsubsection{Cavity Hamiltonian}
\label{subsec:bosonic_circuit}

Turning now to the cavity term, each Trotter step contains the gate
$\exp(\rmi\theta_{\mathrm{cav}}\,\hat x_{\mathrm{anc}}\otimes\hat n_{\mathrm{cav}} )$,
with $\theta_{\mathrm{cav}}=\omega_{\mathrm{cav}}\Delta\theta$.
Note that this operation corresponds to the controlled phase rotation gate
discussed in Ref.~\cite{budinger2024alloptical}.
To proceed, the photon number operator is expressed in terms of
quadratures,
$\hat n_{\mathrm{cav}} =(\hat x_{\mathrm{cav}}^2+\hat p_{\mathrm{cav}}^2-\bbI)/2$,
and the gate is split into three contributions.
The constant term only acts on the ancilla, and reduces to a displacement
$\hat D(-\rmi\theta_{\mathrm{cav}}/(2\sqrt2))$.
The $\hat p_{\mathrm{cav}}^2$ term is obtained from the $\hat x_{\mathrm{cav}}^2$
one by a phase rotation of the cavity mode,
\begin{multline}
\exp(\frac{\rmi\theta_{\mathrm{cav}}}{2}\,\hat x_{\mathrm{anc}}\otimes\hat p_{\mathrm{cav}}^2)
\\
= \hat R_{\mathrm{cav}}(\tfrac\pi2)\,
\exp(\frac{\rmi\theta_{\mathrm{cav}}}{2}\,\hat x_{\mathrm{anc}}\otimes\hat x_{\mathrm{cav}}^2)
\hat R_{\mathrm{cav}}(\tfrac\pi2)^\dag \ .
\label{eq:cavity_rotation}
\end{multline}
The only remaining gate is thus cubic in the quadratures, and couples the
ancilla to the cavity mode.
This is where the beamsplitter comes into play: rewriting
$\widehat{\mathrm{BS}}(s)=\exp[\rmi s(\hat x_{\mathrm{anc}}\otimes\hat p_{\mathrm{cav}}-\hat p_{\mathrm{anc}}\otimes\hat x_{\mathrm{cav}})]$,
one readily obtains from Campbell's identity
\begin{equation}
\widehat{\mathrm{BS}}(s)\,\hat x_{\mathrm{anc}}\,\widehat{\mathrm{BS}}(-s)
=
\cos(s)\,\hat x_{\mathrm{anc}}-\sin(s)\,\hat x_{\mathrm{cav}} \ ,
\label{eq:BS_conjugation}
\end{equation}
such that conjugating a single-mode gate of the ancilla by beamsplitters
makes the cavity quadrature appear.
Following Ref.~\cite{budinger2024alloptical}, the cubic gate can thus be
generated by cubic phase gates acting on the ancilla, interleaved with
beamsplitters (see Fig.~\ref{fig:bosonic_circuits}(a)):
\begin{multline}
\exp(\rmi\kappa\,\hat x_{\mathrm{anc}}\otimes\hat x_{\mathrm{cav}}^2) \\
= \widehat{\mathrm{BS}}(-s)\,\hat V_\text{anc} (\gamma)\,\widehat{\mathrm{BS}}(2s)\, \\
\times \hat V_\text{anc} (\gamma)\,\widehat{\mathrm{BS}}(-s)\,\hat V_\text{anc} (-\beta) \ ,
\label{eq:cubic_QND}
\end{multline}
with $\kappa=6\gamma\cos(s)\sin^2(s)$ and $\beta=2\gamma\cos^3(s)$, the
desired gate being obtained for $\kappa=\theta_{\mathrm{cav}}/2$.
Indeed, according to Eq.~\eqref{eq:BS_conjugation}, the two conjugated
cubic phase gates generate $\gamma(\cos(s)\hat x_{\mathrm{anc}}\pm\sin(s)\hat x_{\mathrm{cav}})^3$,
whose sum only retains the $\hat x_{\mathrm{anc}}^3$ and $\hat x_{\mathrm{anc}}\otimes\hat x_{\mathrm{cav}}^2$
contributions, the former being removed by the last cubic phase gate.
Importantly, Eq.~\eqref{eq:cubic_QND} is exact, such that the only
approximation affecting the cavity term is the Trotter splitting of the
non-commuting $\hat x_{\mathrm{cav}}^2$ and $\hat p_{\mathrm{cav}}^2$
contributions, as also done in Ref.~\cite{budinger2024alloptical}.
Each cavity mode thus requires a fixed number of beamsplitters, {\em i.e.}
$\mathcal O(N_{\mathrm{modes}})$ entangling gates per Trotter step for
$N_{\mathrm{modes}}$ cavity modes.

\subsubsection{Light--Matter Interaction Hamiltonian}
\label{subsec:hybrid_circuit}

Finally, let us turn to the light--matter interaction
$\hat{H}_{\rm mol-cav}$ defined in Eq.~\eqref{eq:light_matter_hamiltonian}.
Mapping the dipole operator onto Pauli strings,
$\boldsymbol\lambda\cdot\hat{\mathbf d}=\sum_k d_k\hat P_k$ with
$\mathcal O(N_{\mathrm{qubits}}^2)$ terms, and using
$\hat b_{\mathrm{cav}}^\dagger+\hat b_{\mathrm{cav}}=\sqrt2\,\hat x_{\mathrm{cav}}$ (Eq.~\eqref{eq:quadratures}),
each Trotter step contains gates of the form
$\exponential(-\rmi\theta_k\,\hat x_{\mathrm{anc}}\otimes\hat x_{\mathrm{cav}}\otimes\hat P_k)$,
with $\theta_k=\sqrt{\omega_{\mathrm{cav}}}\,d_k\Delta\theta$.
This term combines both mechanisms introduced above.
To build the seed gate, the cross term
$\hat x_{\mathrm{anc}}\otimes\hat x_{\mathrm{cav}}$ is first generated from
squared quadratures using Eq.~\eqref{eq:BS_conjugation}, such that (see Fig.~\ref{fig:bosonic_circuits}(b)):
\begin{multline}
\exp(-\rmi t\cos(s)\sin(s)\,\hat x_{\mathrm{anc}}\otimes\hat x_{\mathrm{cav}}\otimes\hat Z)
\\
\begin{aligned}
&=
\exp(-\tfrac{\rmi t}{2}\cos^2(s)\,\hat x_{\mathrm{anc}}^2\otimes\hat Z )
\\
&\times
\exp(-\tfrac{\rmi t}{2}\sin^2(s)\,\hat x_{\mathrm{cav}}^2\otimes\hat Z )
\\
&\times
\widehat{\mathrm{BS}}(s)\,
\exp(\tfrac{\rmi t}{2}\,\hat x_{\mathrm{anc}}^2\otimes\hat Z )
\widehat{\mathrm{BS}}(-s) \ ,
\end{aligned}
\label{eq:seed_int}
\end{multline}
with $t\cos(s)\sin(s)=\theta_k$.
Importantly, this identity is exact: since $\hat x_{\mathrm{anc}}$,
$\hat x_{\mathrm{cav}}$ and $\hat Z$ commute with each other, the
exponential factorizes without any approximation.
As shown in Appendix~\ref{app:gate_identities}, the remaining conditional quadratic phase gates
$\exponential(\rmi t'\,\hat x^2\otimes\hat Z)$, acting on either mode, are then
also obtained exactly by conjugating a cubic phase gate with conditional
displacements:
\begin{multline}
\rme^{\rmi t'\hat x^2\otimes\hat Z}
=
\hat R^{Z}(2\gamma s^3)\,
\hat D\left(\tfrac{-3\rmi\gamma s^2}{\sqrt2}\right)
\hat V(-\gamma)
\\
\times
\widehat{\mathrm{CD}}\left(\tfrac{-s}{\sqrt2}\right)
\hat V(\gamma)\,
\widehat{\mathrm{CD}}\left(\tfrac{s}{\sqrt2}\right) \ ,
\label{eq:conditional_quadratic}
\end{multline}
with $t'=3\gamma s$.
The seed gate is finally extended to arbitrary Pauli strings as for the
molecular term using CNOT conjugation, which leads to
$\mathcal O(N_{\mathrm{qubits}}^3N_{\mathrm{modes}})$ entangling gates per
Trotter step.
As for the cavity term, the decomposition of each gate is thus exact, and
Trotterization is only required to combine the different Pauli strings and
cavity modes.

\subsubsection{Entangling-Gate Cost and Squeezing Trade-offs}
\label{sec:gate_cost}

To conclude this section, let us now gather the different elements
discussed above to evaluate the overall cost of the QPE circuit.
Following Eq.~\eqref{eq:trotter_expansion}, the controlled evolution
generated by the Pauli--Fierz Hamiltonian is first approximated by a
product of $N$ Trotter steps. Each gate of a given Trotter step is then
decomposed exactly into elementary gates, as detailed in the previous
subsections, such that the Trotter expansion is the only approximation
in the circuit. Collecting the molecular, cavity and light--matter contributions, the total number of entangling gates reads
\begin{equation}
\mathcal N_{\mathrm{gate}}
=
\mathcal O\big(N\,(N_{\mathrm{qubits}}^5+N_{\mathrm{modes}}+N_{\mathrm{qubits}}^3N_{\mathrm{modes}})\big) \ ,
\label{eq:gate_count}
\end{equation}
where the cost of each of the $N$ Trotter steps is dominated by the
molecular term as long as $N_{\mathrm{modes}}\lesssim N_{\mathrm{qubits}}^2$.
Note that Eq.~\eqref{eq:gate_count} only counts entangling gates: the actual
circuit depth also depends on gate scheduling and hardware connectivity,
while the physical cost of the elementary gates of Table~\ref{tab:gates}
(in particular cubic phase gates) is not evaluated here.

Importantly, the QPE circuit depth is set by the number of Trotter steps $N = \theta/\Delta\theta$,
whereas the spectral width is set by $\theta \rme^r$
(see Eq.~\eqref{eq:QPE_spectral_width}). As discussed in
Appendix~\ref{app:rescaling}, at fixed number of Trotter steps $N$ (and thus
circuit depth), squeezing the ancilla by a factor $\rme^r$ and increasing both
$\theta$ and $\Delta\theta$ by the same factor are strictly equivalent: both
improve the resolution without increasing the gate count, as long as the
dilated Trotter step $\Delta\theta\,\rme^r$ remains compatible with the
targeted accuracy.
This equivalence opens interesting trade-offs between ancilla squeezing,
circuit depth and gate parameters. For instance, at fixed spectral width and
circuit depth, squeezing reduces all programmed gate angles by a factor
$\rme^{-r}$ at unchanged Trotter error, which may shorten execution times on
hardware where gate durations scale with these angles. Alternatively, at
fixed spectral width and Trotter step, it reduces the number of Trotter steps
by a factor $\rme^{-r}$, at the cost of a Trotter error bound increased by
$\rme^{r}$.
For the sake of conciseness, we do not discuss these trade-offs further here,
and refer the interested reader to Appendix~\ref{app:resource_scaling} and
Table~\ref{tab:squeezing_budgets} for more details.

\section{Numerical results and Discussion}
\label{sec:emulation}

We now illustrate the performance of the hybrid qubit--qumode
QPE circuit architecture introduced in Sec.~\ref{sec:gate_decomposition} to
resolve the Rabi splitting of a prototypical cavity QED system: the
H$_2$ molecule coupled to a single cavity mode.  
After detailing the computational setup, we first consider the ideal case in which the system register is prepared in a polaritonic eigenstate. We use this setting to illustrate the \textit{well-prepared} strategy and to examine how increasing the pseudo-time $\theta$ brings the output density closer to the  \textit{single-shot} strategy.
We then turn to a much simpler, easier-to-prepare product
state, used as a probe of the Rabi splitting along the dissociation
curve of H$_2$. In this case, we show how squeezing the ancilla
resolves the polaritonic doublet at fixed circuit depth, and discuss
the accuracy of the \textit{well-resolved} strategy. Together, these
two settings illustrate the three measurement strategies previously
discussed in Sec.~\ref{sec:spectral_resolution}.

\subsection{Computational Details}
\label{subsec:comp_details}

In all our benchmark simulations, we work in atomic units and consider a single cavity mode with frequency
$\omega_{\mathrm{cav}} = 1.0$~Ha that is polarized along the H$_2$ molecular
axis with a light--matter coupling strength
$\lambda = 0.08$. The electronic structure is described in the
STO-3G basis, so that the physical register consists of four qubits
encoding the four spin-orbitals of H$_2$ via the Jordan--Wigner mapping
(see Sec.~\ref{sec:mapping}) and one qumode representing the cavity,
complemented by the ancillary qumode used for the phase readout. The
ancillary qumode is always initialized in a squeezed vacuum state, with
squeezing parameters guided by the experimental values discussed in
Sec.~\ref{sec:mapping}.
The first-order Trotter circuit uses a step duration fixed to
$\Delta\theta = 0.01\,\mathrm{Ha}^{-1}$ and is numerically emulated with
\texttt{Bosonic-Qiskit}~\cite{stavenger2022c2qa}, retaining a maximum
of $63$ and $3$ bosons in the Fock spaces of the ancillary and cavity
qumodes, respectively. In all simulations, the Hamiltonian is shifted
by the mean energy of the initial state,
$\hat{H} \to \hat{H} - \langle\Psi_{\mathrm{ini}}\rvert
\hat{H}\lvert\Psi_{\mathrm{ini}}\rangle$, so that the relevant
energy distribution lies close to zero. This keeps the momentum displacement
of the ancilla small, and hence its occupation in the truncated Fock
space, which allows for a lower cutoff and cheaper classical emulations.
This constant is added back to the measured energies when presenting the
results. The energy distributions $P(E)$ are computed exactly from the
final state of the emulated circuit ({\em i.e.} without explicit sampling of
the distribution).
All QED-FCI reference results are obtained with the
\texttt{QuantNBody} package, developed by some of the present
authors~\cite{yalouz2022quantnbody}.

\subsection{Polaritonic Spectroscopy from Exact Light--Matter Eigenstates}

We first consider
the ideal scenario in which the system register is initialized directly
in an eigenstate of the polaritonic doublet, such as
\begin{equation}
    \lvert\Psi_{\mathrm{ini}}\rangle = \lvert\Psi_k\rangle,
     \text{ with } k=1,2 \ .
    \label{eq:psi_ini_eigen}
\end{equation}
This situation could be approached by investing sufficient
computational resources in a preceding state-preparation circuit, for
instance a variational ansatz optimized for each target state, as
demonstrated in our previous work on polaritonic
eigenstates~\cite{chiari2025abinitio}. Here, we assume that such a
preparation is achievable and supply the two exact eigenstates
$\lvert\Psi_1\rangle$ and $\lvert\Psi_2\rangle$ separately as inputs to
two independent QPE runs. In this setting, we focus on the role of the
pseudo-time $\theta$, which controls the spectral resolution of the
measurement and, hence, the extraction of the Rabi splitting. To this
end, we fix the internuclear distance to $R = 0.74$~\AA{}, for which
the QED-FCI reference gives a Rabi splitting of
$\Omega_R = E_2 - E_1 = 0.133$~Ha, and the ancilla squeezing parameter
to $r = 1.7$, and compare the results obtained for two values of the
pseudo-time, $\theta = 1$ and $10\,\mathrm{Ha}^{-1}$ (i.e. circuits containing $N = 100$
and $1000$ Trotter steps, respectively at fixed $\Delta\theta = 0.01\,\mathrm{Ha}^{-1}$).

\begin{figure}[t]
    \centering
    \includegraphics[width=\columnwidth]{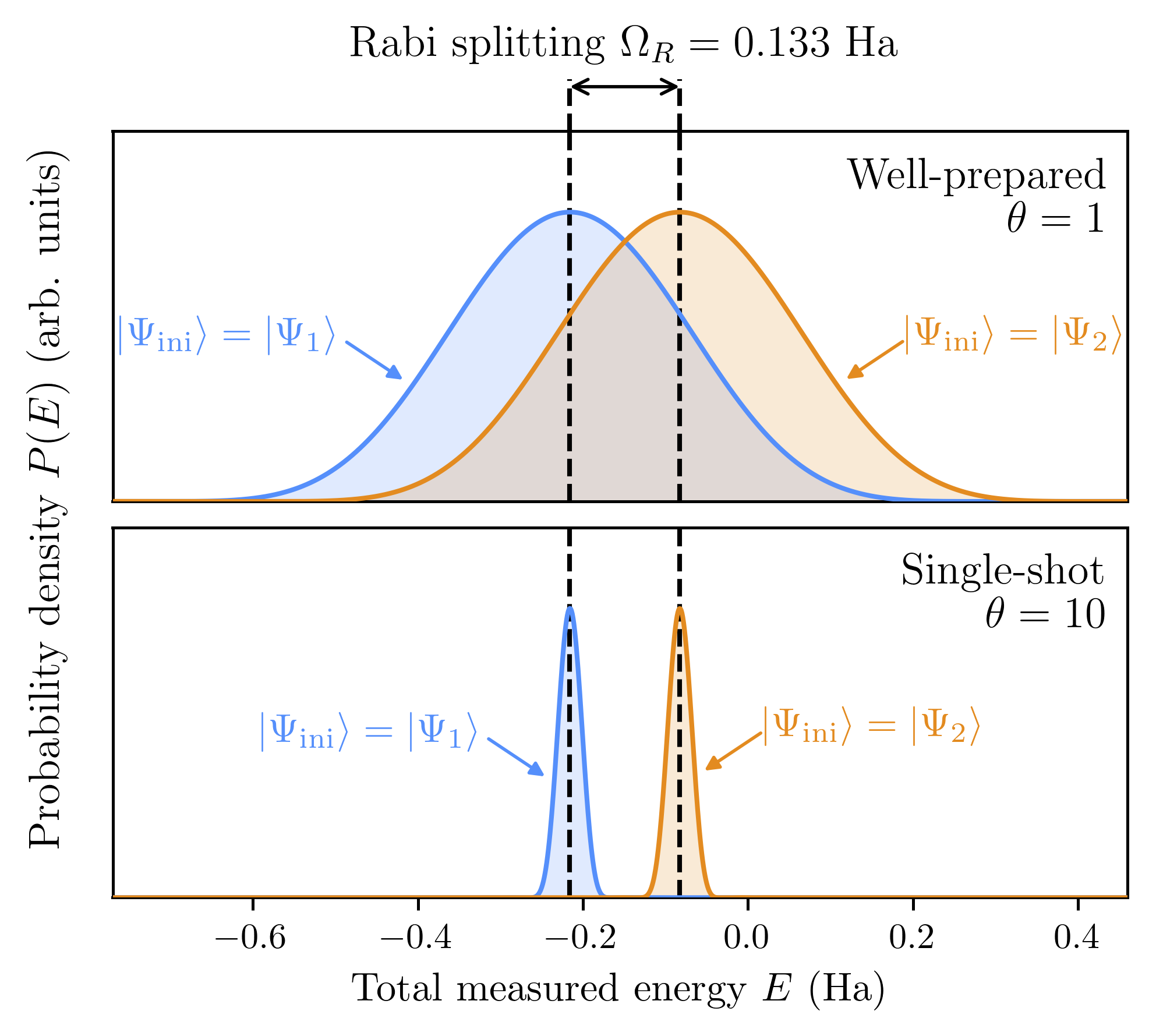}
\caption{QPE energy distributions $P(E)$ for H$_2$ at
$R=0.74$~\AA{}, obtained by separately preparing the lower
polaritonic eigenstate $\lvert\Psi_1\rangle$ (blue) and the upper
polaritonic eigenstate $\lvert\Psi_2\rangle$ (orange). The dashed
lines indicate the QED-FCI eigenenergies, separated by
$\Omega_R=0.133$~Ha. The upper and lower panels show the
\textit{well-prepared} strategy and a ``coarse'' version of \textit{single-shot} strategy at $\theta=1$ and
$10\,\mathrm{Ha}^{-1}$, respectively, with $r=1.7$ in both cases. 
  } 
\label{fig:results_splitting}  
\end{figure}

Figure~\ref{fig:results_splitting} shows the corresponding energy
distributions $P(E)$, which illustrate two of the measurement
strategies discussed in Sec.~\ref{sec:spectral_resolution}:
\textit{i)} the \textit{well-prepared} strategy for
$\theta = 1\,\mathrm{Ha}^{-1}$ (upper panel), and \textit{ii)} a ``coarse version'' of the
\textit{single-shot} deterministic strategy for
$\theta = 10\,\mathrm{Ha}^{-1}$ (lower panel).

We first focus on the \textit{well-prepared} strategy shown in the
upper panel of Fig.~\ref{fig:results_splitting}, for which
$\theta = 1\,\mathrm{Ha}^{-1}$. Here, the spectral width is
$\sigma = (\sqrt{2}\,\theta \rme^{r})^{-1} \simeq 0.129$~Ha, comparable to
the Rabi splitting itself, so the two energy distributions overlap
substantially. However, because each distribution originates from a
separate state preparation, it can be fitted independently with a
Gaussian (not shown in Fig.~\ref{fig:results_splitting}). The
difference between the two fitted centers yields an estimate of the
Rabi splitting within approximately $0.1$~mHa of the QED-FCI
reference, {\em i.e.} a relative error of about $0.07\%$, which reveals the
excellent agreement between both methods here. Note that, in an actual
experiment, each distribution presented in
Fig.~\ref{fig:results_splitting} would instead be reconstructed from a
finite number $M$ of measurements. In this context, one can provide an
estimate of the number of measurements required to reach chemical
accuracy, $\varepsilon_R = 1.6$~mHa:  
following Eq.~\eqref{eq:SE_well_prepared} and Table~\ref{tab:measurement_regimes},
this requires $\varepsilon_R \simeq 6\sigma/\sqrt{M}$,
{\em i.e.} $M \sim 10^{5}$ measurements in total for the two prepared eigenstates,
with only $N = 100$ Trotter steps.
 
\label{sec:eigenstates}

\begin{figure*}[t]
    \centering 
    \includegraphics[width=\textwidth]{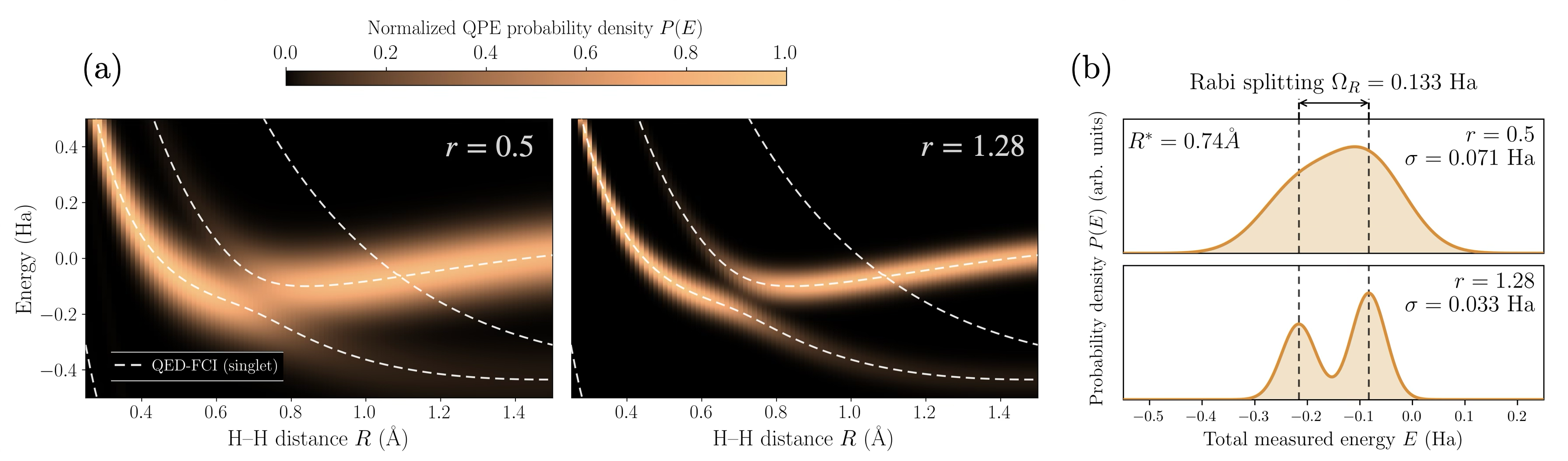}
    \caption{
Energy probability density $P(E)$ obtained with the hybrid
qubit--qumode QPE algorithm for H$_2$, starting from the initial state
$\lvert\Psi_{\mathrm{ini}}\rangle = \lvert\mathrm{HF}\rangle\otimes
\lvert 1\rangle_{\mathrm{cav}}$ of Eq.~\eqref{eq:psi_ini}, {\em i.e.} the
electronic Hartree--Fock ground state with one photon in the cavity.
The cavity mode has a frequency $\omega_{\mathrm{cav}} = 1.0$~Ha and a
coupling strength $\lambda = 0.08$. All results use the same
pseudo-time $\theta = 6\,\mathrm{Ha}^{-1}$ and Trotter step
$\Delta\theta = 0.01\,\mathrm{Ha}^{-1}$ ({\em i.e.} the same circuit depth,
with $N = 600$ Trotter steps), and differ only in the squeezing
parameter of the ancillary qumode, $r = 0.5$ or $r = 1.28$.
(a)~$P(E)$ as a function of the H--H distance $R$ for $r = 0.5$ (left)
and $r = 1.28$ (right). White dashed lines correspond to QED-FCI
reference energies in the singlet subspace. For visualization
purposes, the probability density is rescaled by its maximum value
over the entire set of geometries.
(b)~Cuts of $P(E)$ at $R^{*} = 0.74$~\AA{} for $r = 0.5$ (top) and
$r = 1.28$ (bottom). Black dashed lines indicate the two first
QED-FCI excited energies, separated by the Rabi splitting
$\Omega_R = 0.133$~Ha. For $r = 0.5$, the two polaritonic peaks merge
into a single broad feature ($\sigma = 0.071$~Ha $> \Omega_R/2$),
whereas for $r = 1.28$ the lower and upper polaritons are clearly
resolved ($\sigma = 0.033$~Ha $< \Omega_R/2$) at identical circuit
depth. 
}
    \label{fig:PES}
\end{figure*}

We now turn to the lower panel of Fig.~\ref{fig:results_splitting},
obtained for a larger pseudo-time $\theta = 10\,\mathrm{Ha}^{-1}$,
which brings us closer to the \textit{single-shot} deterministic regime
discussed in Sec.~\ref{sec:spectral_resolution}. Compared to the
previous case, the pseudo-time has been increased here by a factor of
ten, which reduces the spectral width by an order of magnitude, to
$\sigma \simeq 0.0129$~Ha ({\em i.e.} about one tenth of the Rabi
splitting). As readily seen in Fig.~\ref{fig:results_splitting}, the
two peaks are then so well separated that each individual measurement
can be unambiguously assigned to one polaritonic branch. However, the
energy estimate provided by a single shot still remains coarse in the
present setting: for two independent outcomes, the standard deviation
of their difference is $\sqrt{2}\,\sigma \simeq 0.0183$~Ha, which is
still about $14\%$ of the present Rabi splitting. One can then
estimate what would be necessary to reach the fully deterministic
regime at chemical accuracy. This would require $\varepsilon_R \simeq 3\sqrt{2}\,\sigma$ (see Table~\ref{tab:measurement_regimes}), and hence $\theta \rme^{r} \simeq 1.9\times10^{3}$~Ha$^{-1}$. With $r = 1.7$ and $\Delta\theta = 0.01$~Ha$^{-1}$, this corresponds to $\theta \simeq 340$~Ha$^{-1}$, and thus to a circuit implementing $N \sim 3\times10^{4}$ Trotter steps, which represents several hundred times more than for the well-prepared strategy discussed before.
This quick estimate illustrates the high cost one should pay if we want 
to implement a very accurate \textit{single-shot} deterministic strategy.

 \subsection{Polaritonic Spectroscopy from a Simple Light--Matter Product State}
 
In more realistic situations, preparing an exact eigenstate of the
system is generally out of reach and may not even be desirable due to
quantum resource limitations. To study the spectroscopy of a polaritonic system, we may then imagine a situation where we
instead choose to prepare a much simpler initial state, such as
\begin{equation}
    \lvert\Psi_{\mathrm{ini}}\rangle
    = \lvert\mathrm{HF}\rangle \otimes \lvert 1\rangle_{\mathrm{cav}} \ ,
    \label{eq:psi_ini}
\end{equation}
{\em i.e.} the Hartree--Fock configuration dressed with a single cavity
photon. With the electron--photon mapping introduced in
Sec.~\ref{sec:mapping}, the light and matter configurations of this product state can be
prepared independently and efficiently. Starting with all qubits and
qumodes in their $\ket{0}$ states, the Hartree--Fock configuration of
H$_2$ requires only two Pauli $X$ gates, one on each qubit representing an
occupied spin orbital. Concerning the qumode describing the cavity,
the one-photon Fock state $\lvert 1\rangle_{\mathrm{cav}}$ can be
prepared on superconducting hardware using an auxiliary qubit coupled
to the cavity, for example through a resonant qubit--resonator
swap~\cite{hofheinz2009synthesizing,yin2013catch} or a driven
transmon--cavity sideband
transition~\cite{milul2023superconducting,huang2026fast}.

Beyond its simplicity, the choice of $\lvert\Psi_{\mathrm{ini}}\rangle$
is also physically motivated. As discussed in
Sec.~\ref{sec:Discussion_Rabi_splitting},
$\lvert\Psi_{\mathrm{ini}}\rangle$ approximates one of the two main
configurations supporting the Rabi splitting near resonance (see
Eq.~\eqref{eq:two_level_polaritons}), and thus has significant weight
on both members of the polaritonic doublet. The QPE algorithm should
therefore yield two peaks, centered at $E_1$ and $E_2$ and weighted by
$|\psi_k|^2$ ({\em i.e.} the
populations of the polaritonic eigenstates in the expansion of
Eq.~\eqref{eq:QPE_initial_state}), provided
that the spectral resolution is sufficient to separate them. In this
setting, we focus on the role of the ancilla squeezing $r$, which
is expected to improve the resolution $\sigma$ at fixed circuit depth 
(see Eq.~\eqref{eq:QPE_spectral_width}). To this end, all
emulations are performed with the same pseudo-time
$\theta = 6\,\mathrm{Ha}^{-1}$ and same circuit depth
 $N = 600$ Trotter steps. We first scan the polaritonic potential
energy surfaces along the dissociation of H$_2$, before assessing the
accuracy with which the Rabi splitting can be extracted at resonance.

\subsubsection{Scanning Polaritonic Potential Energy Surfaces}

Starting from the input state $\lvert\Psi_{\mathrm{ini}}\rangle$ defined in
Eq.~\eqref{eq:psi_ini}, Fig.~\ref{fig:PES}(a) shows the potential energy surface scan obtained with the hybrid qubit--qumode QPE algorithm. For each molecular geometry, with H--H
distances ranging from 0.25 to 1.5~\AA, the results are displayed as a
heatmap of the probability density. 
The two heatmaps differ only in the squeezing parameter of the
ancillary qumode: $r = 0.5$ (left) and $r = 1.28$ (right). The
corresponding cuts at $R^{*} = 0.74$~\AA{}, close to the
cavity--molecule resonance, are shown in Fig.~\ref{fig:PES}(b). 
As a guide to the eye, we also represent the QED-FCI results with
white dashed lines, only the two polaritonic branches carrying a significant
signal, as expected from the choice of $\lvert\Psi_{\mathrm{ini}}\rangle$.

Let us first focus on the case $r = 0.5$ (left heatmap). According to
the resolution criterion established in
Sec.~\ref{sec:spectral_resolution}, the present Rabi splitting is
expected to become spectrally resolved for squeezing parameters
exceeding $r_{\mathrm{crit}} \simeq 0.57$, assuming equal spectral
weights of the two polaritonic branches. Consistent with this
prediction, the spectral width
$\sigma = (\sqrt{2}\,\theta \rme^{r})^{-1} \simeq 0.071$~Ha is here too
large to resolve the Rabi splitting $\Omega_R \simeq 0.133$~Ha, and the
signal  takes the form of a single broad band. Interestingly, this band
smoothly interpolates between the two polaritonic branches through the
resonance region. However, the expected light-induced avoided crossing
is poorly resolved and the two polaritonic branches cannot be clearly distinguished. This
is confirmed by the cut at $R^{*}=0.74$\AA{} (top panel of
Fig.~\ref{fig:PES}(b)), which displays a single broad maximum lying
between $E_1$ and $E_2$.

Let us now turn to the case $r = 1.28$ (right heatmap), which
corresponds to squeezing levels demonstrated on superconducting
platforms~\cite{eickbusch2022fast}. Here, the spectral width is
reduced to $\sigma \simeq 0.033$~Ha, and the two polaritonic branches
become clearly resolved. At short distances, the probability density
follows the lower polariton, which is dominated by the
$\lvert\mathrm{HF}\rangle\otimes\lvert 1\rangle_{\mathrm{cav}}$
configuration far from resonance. When approaching the resonance, the
weight progressively transfers to the upper branch, and both peaks
coexist in the region $R \simeq 0.6$--$0.8$~\AA, directly revealing the
light-induced avoided crossing and the associated Rabi splitting. This
is confirmed by the cut at $R^{*}$ (bottom panel of
Fig.~\ref{fig:PES}(b)), which displays two well-separated peaks
centered on the QED-FCI energies $E_1$ and $E_2$. Beyond the
resonance, the signal follows the upper polariton, which in turn has
acquired the dominant
$\lvert\mathrm{HF}\rangle\otimes\lvert 1\rangle_{\mathrm{cav}}$
character, while the lower branch, now dominated by the electronically
excited configuration with an empty cavity, fades out. Importantly, let
us recall that this improvement of the spectral
resolution with respect to $r = 0.5$ is obtained at strictly identical
circuit depth, and only stems from increasing the squeezing parameter.

\subsubsection{Rabi Splitting Evaluation by Multi-Gaussian Fitting }

We now turn to the extraction of the Rabi splitting from the resolved
distribution obtained at $R^{*} = 0.74$~\AA{} and $r = 1.28$ (see
the bottom panel of Fig.~\ref{fig:PES}(b)). In this setting, the two
polaritonic peaks are well separated, and we can apply the
\textit{well-resolved} probabilistic strategy, which completes the
illustration of the three measurement strategies of
Sec.~\ref{sec:spectral_resolution} (the well-prepared and single-shot
strategies having been illustrated in
Fig.~\ref{fig:results_splitting}). To this end, the QPE output density
$P(E)$ is fitted with the two-Gaussian model
\begin{equation}
    P_{\mathrm{fit}}(E) = \sum_{k=1,2} \frac{w_k}{\sqrt{2\pi}\,\sigma}
    \exp\!\left[-\frac{(E-E_k)^2}{2\sigma^2}\right],
    \label{eq:fit_model}
\end{equation}
which directly follows from Eq.~\eqref{eq:QPE_probability_squeezed}
restricted to the polaritonic doublet. The common width is fixed to
its theoretical value $\sigma = (\sqrt{2}\,\theta \rme^{r})^{-1}$, such
that only the centers $E_k$ and the weights $w_k$ are optimized, the
latter providing estimates of the populations $|\psi_k|^2$ (see Eq.~\eqref{eq:QPE_initial_state}).

The results are gathered in Table~\ref{tab:qpe_spectral_results}.
Here, the polaritonic eigenenergies are recovered within
$2\times10^{-5}$~Ha of the QED-FCI reference, and the Rabi splitting
within $5\times10^{-5}$~Ha, {\em i.e.} a relative error of about 0.04\%,
well below chemical accuracy. The spectral weights are also very well
reproduced with $\sim 10^{-4}$ discrepancy (their sum,
$w_1 + w_2 \simeq 0.985$, reflects the small residual overlap of
$\lvert\Psi_{\mathrm{ini}}\rangle$ with the other states of the singlet
subspace). Note that, since $P(E)$ is computed exactly from the emulated final
state, these small deviations do not originate from statistical noise,
but only from the Trotter error, the Fock-space truncation and the
fitting procedure.
The small deviations of Table~\ref{tab:qpe_spectral_results} show
that this error nevertheless remains very modest here.

\begin{table}[t]
    \centering
    \begin{tabular*}{\columnwidth}{@{\extracolsep{\fill}}lccccc}
        \hline\hline
        Method & $E_1$ (Ha) & $E_2$ (Ha) & $\Omega_R$ (Ha)
               & $w_1$ & $w_2$ \\
        \hline
        QPE     & $-0.21592$ & $-0.08281$ & $0.13312$
                & $0.40862$ & $0.57603$ \\
        QED-FCI & $-0.21591$ & $-0.08283$ & $0.13307$
                & $0.40893$ & $0.57581$ \\
        \hline\hline
    \end{tabular*}
    \caption{Polaritonic energies, Rabi splitting, and spectral
    weights extracted from the QPE energy distribution at
    $R=0.74$~\AA{} for $r=1.28$, compared with the
    corresponding QED-FCI reference values.}
    \label{tab:qpe_spectral_results}
\end{table}

To conclude, let us discuss what this result would imply in an actual
experiment, where the distribution would instead be reconstructed from
a finite number $M$ of measurements. In this context, one can provide
an estimate of the number of measurements required to reach chemical
accuracy. Using Eq.~\eqref{eq:QPE_splitting_precision} with the
weights of Table~\ref{tab:qpe_spectral_results}, the standard error on
the Rabi splitting reads
$\mathrm{SE}(\Omega_R) \simeq 0.067/\sqrt{M}$~Ha, such that reaching
chemical accuracy with a 99.7\% confidence interval (see
Table~\ref{tab:measurement_regimes}) would require
$M \gtrsim 1.6\times10^{4}$ measurements. Note that this is only a
lower bound, since $6\sigma > \Omega_R$ here, such that the two peaks
cannot be fitted fully independently. Compared with the well-prepared
strategy of Sec.~\ref{sec:eigenstates}, the present setting thus
requires about one order of magnitude fewer measurements in total and relies on
a single, much simpler initial state, at the price of a six times
deeper circuit. Moderate squeezing of the ancilla therefore makes the
well-resolved strategy a practical compromise between circuit depth,
number of measurements, and initial state preparation.

\section{Conclusion}
\label{sec:conclusion}

In this work, we have developed a hybrid qubit--qumode quantum phase
estimation algorithm tailored to cavity QED, with a particular focus on
resolving polaritonic Rabi splittings induced by light--matter interaction.
In our approach, a single
ancillary qumode controls the time evolution generated by the
Pauli--Fierz Hamiltonian on a hybrid register, in which qubits encode
the molecular electronic structure and a qumode encodes the photonic field
in cavity.

Depending on the ancilla's spectral width, we have identified three resolution regimes, which lead to three strategies to extract the Rabi splitting:
a deterministic \textit{{single-shot}} strategy, a
\textit{well-resolved} probabilistic strategy based on the statistics of
repeated measurements, and a \textit{well-prepared} probabilistic strategy in
which a low resolution is compensated by an accurate initial state.
Going beyond the idealized picture of a global qumode-controlled gate (which was assumed in the original work of Liu {\em et al.} \cite{liu2016powerqumode}),
we have then introduced an explicit circuit architecture for the
controlled Pauli–Fierz evolution based on a first-order Trotter
product formula. Each Trotter term is decomposed exactly into
elementary gates available on hybrid qubit--qumode platforms, either
natively or through compilation, yielding a polynomial
entangling-gate count dominated by the molecular contribution.
Importantly, we have shown that, even in such a Trotterized approach, squeezing the
ancillary qumode acts as a dilation of the effective simulation time
thus improving the accessible spectral resolution.

We have then assessed these developments through numerical emulations of
H$_2$ coupled to an optical cavity. Starting from polaritonic
eigenstates, we have illustrated the trade-off between circuit depth
and number of measurements underlying the different extraction
strategies. Starting from the much simpler
$\lvert\mathrm{HF}\rangle\otimes\lvert 1\rangle_{\mathrm{cav}}$ state,
we have shown that a single QPE scan along the dissociation curve
directly reveals the light-induced avoided crossing and the associated
Rabi splitting, provided that the ancilla is sufficiently squeezed,
at fixed circuit depth.
Finally, at resonance, a two-Gaussian fit of the resolved distribution recovers
the QED-FCI Rabi splitting within 0.05~mHa, with an estimated
$\sim 10^{4}$ measurements required to reach chemical accuracy.

Naturally, the present work is a first step in the development of
hybrid qubit--qumode QPE for polaritonic problems, and motivates a
series of questions that could represent interesting starting points
for future work. First, as underlined in Appendix~\ref{app:resource_scaling},
tight bounds on the Trotter error remain to be worked out, as the usual
bound in $\theta^2/N$ may not apply to unbounded operators in infinite
dimensions, such as $\hat{n}_\text{cav}$ and $\hat{x}_\text{cav}$
appearing in the Pauli--Fierz Hamiltonian. Even when it applies (for
specific choices of initial states, for instance), the tightness of the
bound is not ensured in general and should be investigated in order to provide
an accurate estimate of the required number of Trotter steps, and thus of
the total circuit depth. Another research direction is the systematic 
extension of the compilation strategies pioneered in previous works~\cite{kalajdzievski2019exact,budinger2024alloptical}
to arbitrary systems, described by more complicated fermion--boson and 
boson--boson interaction Hamiltonians.  
All these questions are left for future work.

\begin{acknowledgments}
The authors warmly thank Vincent Robert and Benjamin Lasorne for their
constant support and friendly encouragement, as well as for their
involvement in the supervision of the PhD students contributing to
this work.
This work benefited from State support managed by the ANR under the France 2030 program, referenced by ANR-23-PETQ-0006. 
It is also supported by the Interdisciplinary Thematic Institute QMat, as part of the ITI 2021-2028 program of the University of Strasbourg, CNRS and Inserm, and was supported by IdEx Unistra (ANR-10-IDEX-0002), SFRI STRAT’ US project (ANR-20-SFRI-0012), and EUR QMAT (ANR-17-EURE-0024). Both these fundings were granted under the framework of the French Investments for the Future Program.
\end{acknowledgments}

\appendix

\section{Quadrature Measurement via Balanced Homodyne Detection}
\label{app:homodyne}

The single-qumode QPE protocol discussed in this work requires measuring
the momentum quadrature $\hat p_{\mathrm{anc}}$ of the ancillary qumode
defined in Eq.~\eqref{eq:quadratures}.
In this appendix, we discuss how such a measurement can be realized using
\emph{balanced homodyne detection}.
Since direct measurements of the quadratures are experimentally
challenging, they are usually performed indirectly by coupling the
ancillary qumode to an auxiliary bosonic mode, called the
\textit{local oscillator} (LO), with annihilation (creation) operator
$\hat b_{\mathrm{LO}}$ ($\hat b_{\mathrm{LO}}^\dagger$).

To proceed, the LO is prepared in a coherent state
$|\alpha \rangle_{\mathrm{LO}}$, with
$\alpha_{\mathrm{LO}}=|\alpha_{\mathrm{LO}}|e^{\rmi\phi}$, such that the
initial state of the two modes reads
\begin{equation}
|\Psi_{\mathrm{in}}\rangle
=
|\psi\rangle_{\mathrm{anc}}\otimes|\alpha \rangle_{\mathrm{LO}},
\end{equation}
where $|\psi\rangle_{\mathrm{anc}}$ is the (generally unknown) state of the
ancillary mode.
The two modes are then mixed on a balanced (50:50) beamsplitter,
$|\Psi_{\mathrm{out}}\rangle=\widehat{\mathrm{BS}}(-\tfrac\pi4)|\Psi_{\mathrm{in}}\rangle$,
where $\widehat{\mathrm{BS}}$ is defined in Table~\ref{tab:gates} and acts
on the ancilla and the LO.
With this convention, one readily obtains~(see Refs.~\cite{braunstein2005quantum,yalouz2021encoding})
\begin{equation}
\widehat{\mathrm{BS}}^\dagger(-\tfrac\pi4)
\left(\hat n_{\mathrm{LO}}-\hat n_{\mathrm{anc}}\right)
\widehat{\mathrm{BS}}(-\tfrac\pi4)
=
\hat b_{\mathrm{LO}}^\dagger\hat b_{\mathrm{anc}}
+
\hat b_{\mathrm{anc}}^\dagger\hat b_{\mathrm{LO}} \ ,
\end{equation}
with $\hat n_{\mathrm{LO}}=\hat b_{\mathrm{LO}}^\dagger\hat b_{\mathrm{LO}}$.
In other words, measuring the photon number difference between the two
output ports amounts to measuring an interference operator between the
ancilla and the LO at the input.
Since the coherent state is an eigenstate of $\hat b_{\mathrm{LO}}$, we
then obtain
\begin{gather}
\!\!\!\!\!\!\!\!
\expval{(\hat n_{\mathrm{LO}}-\hat n_{\mathrm{anc}})}{\Psi_{\mathrm{out}}} \squad{10} \\
\squad{3}
=
\sqrt2\,|\alpha_{\mathrm{LO}}|\,
{}_{\mathrm{anc}}\langle\psi|
(\hat x_{\mathrm{anc}}\cos\phi+\hat p_{\mathrm{anc}}\sin\phi)
|\psi\rangle_{\mathrm{anc}} \ . \nonumber
\label{eq:homodyne}
\end{gather}
Balanced homodyne detection thus gives access to the rotated quadrature
of the ancilla, rescaled by the LO amplitude.
Importantly, in the limit of a large LO amplitude,
$|\alpha_{\mathrm{LO}}|\gg1$, this correspondence does not only hold for
expectation values: the distribution of the measured photon number
difference, rescaled by $\sqrt2\,|\alpha_{\mathrm{LO}}|$, reproduces the
full probability distribution of the rotated quadrature.
Choosing $\phi=\pi/2$ thus provides single-shot samples of
$\hat p_{\mathrm{anc}}$, as required by the QPE protocol.

\section{Proof of the ``Ideal'' Quantum Phase Estimation with Single-Qumode Ancilla}
\label{app:proof_qpe}

In this appendix, we provide a proof of the general form of the ancillary qumode  distribution $E=p/\theta$ measured at the end of the circuit. We essentially follow the computation of Ref.~\cite{liu2016powerqumode}. The ancillary qumode is initialized in a state $\ket{\phi}$ and the system register in a state $\ket{\psi}$. Namely, $\ket{\psi} = \sum_k \psi_k \ket{\Psi_k}$, where $\ket{\Psi_k}$ is the eigenstate of $\hat{H}$ with eigenenergy $E_k$. Once the circuit is applied:
\begin{equation}
    \wideop{CU} \ket{\phi} \otimes \ket{\psi} = \sum_k \int \dd{x} \phi(x) \psi_k \exp(\rmi\theta x E_k) \ket{x} \otimes \ket{\Psi_k} \ .
\end{equation}
The ancillary qumode is then in a mixed state described by the reduced density matrix:

\begin{widetext}

\begin{equation}
\begin{split}
    \hat\rho &= \sum_k \expval{ \wideop{CU} \ket{\phi}\otimes \ket{\psi} \bra{\phi} \otimes \bra{\psi} \wideop{CU}^\dag }{\Psi_k} \\
    &= \sum_{k,j,j'} \iint \dd{x}\dd{x'} \phi(x)\phi^\ast(x') \psi_j \psi^\ast_{j'} \exp(\rmi\theta(xE_j - x'E_{j'})) \delta_{jk} \delta_{j'k} \ketbra{x}{x'} \\
    &= \sum_k \abs{\psi_k}^2 \iint \dd{x}\dd{x'} \phi(x)\phi^\ast(x') \exp(\rmi\theta (x-x') E_k) \ketbra{x}{x'} \ .
\end{split}
\end{equation}

Using $\braket{x}{p} = \exp(\rmi px)/\sqrt{2\pi}$, the probability (density) of measuring the quadrature value $p$ is
\begin{subequations}
\begin{align}
    \expval{\hat\rho}{p} &=  \sum_k \frac{\abs{\psi_k}^2}{2\pi} \iint \dd{x}\dd{x'} \phi(x)\phi^\ast(x') \exp(\rmi (x-x') (\theta E_k - p)) \\
    &= \sum_k \frac{\abs{\psi_k}^2}{2\pi} \int\dd{x} \phi(x) \exp(\rmi x (\theta E_k - p)) \times \int\dd{x'} \phi^\ast(x') \exp(\rmi x' (p - \theta E_k)) \\
    &= \sum_k \abs{\psi_k}^2 \widetilde{\phi} (p - \theta E_k) \widetilde{\phi^\ast} (\theta E_k - p) \\
    &= \sum_k \abs{\psi_k}^2 \left| \widetilde{\phi} (p - \theta E_k) \right| ^2  
\end{align}
\end{subequations}
with the Fourier transform convention
\begin{equation}
    \widetilde{\phi} (p) = \frac{1}{\sqrt{2\pi}} \int \exp(-\rmi xp) \phi(x) \dd{x} \ .
\end{equation}

\subsection{Coherent-state ancilla}

Let us now consider the preparation of the ancillary qumode in a coherent state $\ket{\alpha}$, defined as an eigenstate of the annihilation operator, $\hat b_{\rm anc}\ket{\alpha} = \alpha\ket{\alpha}$~\cite{glauber1963coherent}. In particular, taking $\alpha=0$ selects the vacuum state $\ket{0}$.
Using the quadrature operators of Eq.~\eqref{eq:quadratures}, its mean position and momentum are given by $\bra{\alpha}\hat{x}_{\rm anc}\ket{\alpha} = \sqrt{2}\,\Re(\alpha)$ and $\bra{\alpha}\hat{p}_{\rm anc}\ket{\alpha} = \sqrt{2}\,\Im(\alpha)$.
In the position representation, the coherent state depends on these quantities through its wavefunction~\cite{glauber1963coherent,cohen2018mecanique}
\begin{equation}
\begin{split}
    \phi (x) = \braket{x}{\alpha}
    &= \frac{1}{\pi^{1/4}}\, \rme^{-\pqty{\tfrac{1}{\sqrt{2}}x-\alpha}^2}\, \rme^{\frac{1}{2}\pqty{\alpha^2-|\alpha|^2}} \\
    &= \frac{1}{\pi^{1/4}}\, \rme^{-\pqty{x-\sqrt{2}\Re(\alpha)}^2/2}\, \rme^{\rmi\sqrt{2}\Im(\alpha)\pqty{x-\Re(\alpha)/\sqrt{2}}} \ .
\end{split}
\end{equation}

Let us compute the Fourier transform
\begin{subequations}
\begin{align}
    \widetilde{\phi} (p = 2\pi\nu) &= \frac{1}{(2\pi)^{1/2} \pi^{1/4}} \int \dd{x} \rme^{- (x - \sqrt{2}\Re(\alpha))^2/2} \rme^{\rmi \sqrt{2}\Im(\alpha) \pqty{x - \Re(\alpha)/\sqrt{2}}} \rme^{-2\rmi\pi\nu x} \\
    &= \frac{1}{(2\pi)^{1/2} \pi^{1/4}} \rme^{-2\rmi\pi\nu \sqrt{2}\Re(\alpha)} \int \dd{y} \rme^{- y^2/2} \rme^{\rmi \sqrt{2}\Im(\alpha) \pqty{y + \Re(\alpha)/\sqrt{2}}} \rme^{-2\rmi\pi\nu y} \\
    &= \frac{1}{\pi^{1/4}} \rme^{\rmi\Im(\alpha)\Re(\alpha)} \rme^{-\rmi p \sqrt{2}\Re(\alpha)} \rme^{-(p-\sqrt{2}\Im(\alpha))^2/2}
\end{align}
\end{subequations}
so 
\begin{equation}
    P(p) = \frac{1}{\sqrt{\pi}} \sum_k \abs{\psi_k}^2  
    \exp(-{(p - \theta E_k - \sqrt{2}\Im(\alpha))^2})  
\end{equation}
and defining $E = p/\theta$:
\begin{equation}
    P(E) = \frac{\theta}{\sqrt{\pi}} \sum_k \abs{\psi_k}^2 \exp(- \theta^2 \pqty{E - E_k - \frac{\sqrt{2}\Im(\alpha)}{\theta}}^2) \ .
\end{equation}

\end{widetext}

Hence we have shown that the signal is a sum of Gaussian distributions indexed by $k$, each centered on $E_k + \sqrt{2}\Im(\alpha)/\theta$ and with standard deviation $1/(\theta\sqrt{2})$. Changing $\alpha$, for instance for experimental convenience, leaves unchanged the Gaussian nature of the distribution and the resolution of the energetic gaps. In the present work, we choose to consider the special case of $\alpha=0$ which corresponds to initializing the ancillary qumode in its vacuum state.

\subsection{Squeezed-state ancilla}

The squeezed vacuum state is
\begin{equation}
    \ket{r,0} = \exp(\frac{r}{2} (b^{\dag2} - b^2) ) \ket{0} \ .
\end{equation}
We prepare the ancillary qumode in this state so
\begin{equation}
    \phi (x) = \braket{x}{r,0} = \frac{1}{\pi^{1/4}\sqrt{s}} \exp(- \frac{x^2}{2s^2})
\end{equation}
where $s = \exp(r)$.

The Fourier transform yields
\begin{equation}
    \widetilde\phi (p) = \frac{\sqrt{s}}{\pi^{1/4}} \exp(- s^2 \frac{p^2}{2})
\end{equation}
so
\begin{equation}
    P(E) = \frac{s\theta}{\sqrt{\pi}} \sum_k \abs{\psi_k}^2 \exp(- s^2\theta^2 \pqty{E - E_k}^2) \ .
\end{equation}
The signal is now a sum of Gaussian distributions indexed by $k$, each centered on $E_k$ and with a standard deviation $(\sqrt{2}\theta\rme^r)^{-1}$.

\section{Statistical precision on estimated eigenenergies and Rabi splitting}
\label{app:statistics}

In this appendix, we prove the various formulae of Sec.~\ref{sec:spectral_resolution} for the statistical precision on the estimated eigenenergies and on the estimated Rabi splitting, for the three measurement regimes. We explicitly show how these statistical precisions depend on the spectral width and the number of measurements. We recall useful notions of statistical analysis in a first subsection before delving in the mathematical derivations. The results of this appendix are summarized in Table~\ref{tab:measurement_regimes}.

Throughout this appendix, a superscript tilde denotes a statistical estimator.

\subsection{Preliminaries}

For a normally distributed random variable $X$ of mean $\mu$ and standard deviation $\sigma$, the probability of measuring a value of $X$ between $\mu - \varepsilon$ and $\mu+\varepsilon$ reads
\begin{equation}
    \Pr(\abs{X - \mu} \leq \varepsilon) = \erf(\frac{\varepsilon}{\sqrt{2}\sigma}) \ ,
\end{equation}
where $\erf$ is the error function
\begin{equation}
    \erf(x) = \frac{2}{\sqrt{\pi}} \int_0^x \rme^{-t^2} \dd{t} \ .
\end{equation}
The interval $[\mu-\varepsilon, \mu+\varepsilon]$ is then the confidence interval for $X$ with probability $\Pr(\abs{X - \mu} \leq \varepsilon)$.

Let us try to determine $\mu$ from a sample of $N$ values of $X$. Then
\begin{equation}\label{eq:mean_estimator}
    \tilde{\mu} = \frac{1}{N} \sum_{k=1}^N x_k
\end{equation}
is the estimator of the mean. Since the sample is randomly chosen, $\tilde\mu$ is also a random variable, and since $X$ is normally distributed, $\tilde\mu$ is also normally distributed. The standard error on the mean $\mu$ is then the standard deviation of the estimator $\tilde\mu$:
\begin{equation}
    {\rm SE}(\mu) = \frac{\sigma}{\sqrt{N}} \ .
\end{equation}

Recall also that the sum of two independent normally distributed random variables of means $\mu_1,\mu_2$ and standard deviations $\sigma_1,\sigma_2$ is itself normally distributed with mean $\mu_1 + \mu_2$ and standard deviation $\sqrt{\sigma_1^2 + \sigma_2^2}$.

\subsection{Computation of the statistical precisions}

In the {\bf deterministic regime}, each measured energy $E = p_\text{anc}/\theta$ is treated as an approximate value of an eigenenergy $E_k$. We impose that $E$ should be $\varepsilon$-close to $E_k$ with probability $1-\delta$. This defines the statistical precision $\varepsilon = \sqrt{2}\sigma \erf^{-1}(1-\delta)$.

In this regime, each shot is deterministically attributed to one eigenstate, so the random variable measuring $E_1$ and the random variable measuring $E_2$ can be considered independent. Their difference is a normally distributed random variable of mean $\Omega_R$ and standard deviation $\sqrt{2}\sigma$. We impose that this difference should be $\varepsilon_R$-close to $\Omega_R$ with probability $1-\delta$. This defines the statistical precision $\varepsilon_R = 2\sigma \erf^{-1}(1-\delta)$.

In the {\bf well-resolved probabilistic regime}, the eigenenergies $E_k$ are approximated by the centers of the fitted Gaussians. The statistical precision is then given by the goodness-of-fit. We can lower-bound the precision by assuming that, as in the deterministic regime, the peaks are separate enough for each measurement to be confidently attributed to one eigenstate, and so the peaks can be assumed to be independent Gaussian distributions. Instead of performing a two-Gaussian fit, we approximate the centers by the corresponding estimators of the mean $\tilde\mu_k$ described in Eq.~\eqref{eq:mean_estimator}. This estimator is a normally distributed random variable of mean $E_k$ and standard deviation $\SE (E_k) = \sigma/\abs{\psi_k}\sqrt{M}$ since the sample size $\abs{\psi_k}^2M$ is the number of measurements attributed to the $k$th eigenstate.
We impose that $\tilde\mu_k$ should be $\varepsilon$-close to $E_k$ with probability $1-\delta$. This defines the statistical precision $\varepsilon = \sqrt{2} \sigma \erf^{-1}(1-\delta)/\abs{\psi_k}\sqrt{M}$.

The difference $\tilde\mu_2 - \tilde\mu_1$ of these estimators is the estimator of $\Omega_R$. Once again, it is a normally distributed random variable, of mean $\Omega_R$ and standard deviation
\begin{equation}
\begin{split}
    \SE(\Omega_R) &= \sqrt{\SE(E_1)^2 + \SE(E_2)^2} \\
    &= \frac{\sigma}{\sqrt{M}} \sqrt{\frac{1}{\abs{\psi_1}^2} + \frac{1}{\abs{\psi_2}^2}}
\end{split}
\end{equation}
as in Eq.~\eqref{eq:QPE_splitting_precision}.
We impose that $\tilde\mu_2 - \tilde\mu_1$ should be $\varepsilon_R$-close to $\Omega_R$ with probability $1-\delta$. This defines the statistical precision $\varepsilon_R = \sqrt{2}\, \SE(\Omega_R) \erf^{-1}(1-\delta)$.

In the {\bf well-prepared probabilistic regime}, each eigenenergy is estimated by a separate computation. The same reasoning as in the well-resolved regime applies, except the sample size is now $M$, the number of measurements used to obtain the unique eigenenergy associated with the initial (eigen)state. Hence, the standard error on $E_k$ is $\sigma/\sqrt{M}$. 
We impose that $\tilde\mu_k$ should be $\varepsilon$-close to $E_k$ with probability $1-\delta$. This defines the statistical precision $\varepsilon = \sqrt{2} \sigma \erf^{-1}(1-\delta)/\sqrt{M}$.

Twice as many measurements are required to get both $\tilde\mu_1$ and $\tilde\mu_2$, so the standard error on $E_k$ becomes $\sqrt{2}\sigma/\sqrt{M}$ if both energies are measured. In other words, for the same number of measurements, one eigenenergy will be retrieved with more precision than two. Once again, the Rabi splitting estimator $\tilde\mu_2 - \tilde\mu_1$ is a normally distributed random variable with mean $\Omega_R$ and standard deviation $2\sigma/\sqrt{M}$.
We impose that $\tilde\mu_2 - \tilde\mu_1$ should be $\varepsilon_R$-close to $\Omega_R$ with probability $1-\delta$. This defines the statistical precision $\varepsilon_R = 2\sqrt{2} \sigma \erf^{-1}(1-\delta)/\sqrt{M}$.

The values of Table~\ref{tab:measurement_regimes} are obtained by taking confidence intervals at $1-\delta=99.7\%$, and inserting in all previous results $\sqrt{2}\erf^{-1}(99.7\%) \simeq 3$.

\section{Squeezing the Ancilla Qumode as an Effective Time Dilation in the Trotterization}
\label{app:rescaling}

In this appendix, we demonstrate that squeezing the ancillary qumode
acts on the QPE Trotterized circuit as an exact dilation of the pseudo-time
$\theta$ in the algorithm. This extends previous results obtained for
the ideal single-qumode QPE~\cite{liu2016powerqumode}, in which the
controlled evolution was treated as a single exact global gate.

Let us start from the Trotterized operation of
Eq.~\eqref{eq:trotter_expansion}, written here explicitly in terms of the
Trotter step ({\em i.e.} $\theta_k = c_k\Delta\theta$),
\begin{equation}
\hat U^{\mathrm{Trotter}}(\theta,\Delta\theta)
=
\pqty{ \prod_k \exp(\rmi\Delta\theta\, c_k\,\hat x\otimes\hat h_k) }^{N} \ ,
\label{eq:app_trotter_operator}
\end{equation}
where $\hat x$ denotes the position quadrature of the ancilla.
As readily seen in Eq.~\eqref{eq:app_trotter_operator}, the ancilla only
enters the circuit through the combination $\Delta\theta\,\hat x$, which
sets the duration of each Trotter step.

The squeezed vacuum of Eq.~\eqref{eq:ancilla_squeezed_state} reads
$|r,0\rangle_{\mathrm{anc}}=\hat S(r)|0\rangle_{\mathrm{anc}}$, where the
squeezing operator stretches the position and compresses the momentum,
\begin{equation}
\hat S^\dagger(r)\,\hat x\,\hat S(r)
=
\rme^{r}\hat x,
\ \ \text{ and } \ \
\hat S^\dagger(r)\,\hat p\,\hat S(r)
=
\rme^{-r}\hat p \ .
\label{eq:app_squeezing_transformation}
\end{equation}
Conjugating each gate of Eq.~\eqref{eq:app_trotter_operator} by
inserting $\hat S(r)\hat S^\dagger(r)=\bbI$ between successive circuit layers, we
obtain the equivalence
\begin{equation}
\hat S^\dagger(r)\,\hat U^{\mathrm{Trotter}}(\theta,\Delta\theta)\,\hat S(r)
=
\hat U^{\mathrm{Trotter}}(\theta \rme^r,\Delta\theta\,\rme^r) \ ,
\label{eq:app_rescaled_operator}
\end{equation}
the number of Trotter steps $N$ being unchanged.
Note that, for the exact controlled operation of Eq.~\eqref{eq:QPE_unitary},
the same argument simply gives $\hat S^\dagger(r)\,\hat U(\theta)\,\hat S(r)=\hat U(\theta \rme^r)$,
consistently with the spectral width obtained in
Appendix~\ref{app:proof_qpe} for a squeezed ancilla.
Equation~\eqref{eq:app_rescaled_operator} shows that this effective ``time dilation'' survives
the Trotterization, the Trotter step being dilated by the same factor.

The final state of the squeezed protocol can therefore be rewritten as
\begin{equation}
\begin{split}
  \ket{\Psi^{\rm QPE}} &=   \hat U^{\mathrm{Trotter}}(\theta ,\Delta\theta)  \hat S(r) \ket{0}_{\rm anc} \otimes \ket{\psi}_{\rm phys}\\
   &=  \hat S(r) \, \hat U^{\mathrm{Trotter}}(\theta \rme^r,\Delta\theta\,\rme^r)  \ket{0}_{\rm anc} \otimes \ket{\psi}_{\rm phys} \\
   &\equiv \hat S(r) \, \ket{\widetilde  \Psi^{\rm QPE}} \ ,
\end{split}
\end{equation}
where $\ket*{\widetilde\Psi^{\rm QPE}}$ is the final state of the
unsqueezed protocol with dilated parameters.
Note that $\hat S(r)$ is not an additional gate here, but it only results from
an exact rewriting of the final state.
Measuring $\hat p_{\rm anc}$ on $\ket*{\Psi^{\rm QPE}}$ is thus equivalent to
measuring $\hat S^\dagger(r)\,\hat p_{\rm anc}\,\hat S(r)=\rme^{-r}\hat p_{\rm anc}$
on $\ket*{\widetilde\Psi^{\rm QPE}}$, {\em i.e.} the outcomes of both protocols are
related by $p=\rme^{-r}\tilde p$.
Since each protocol divides its outcome by its own pseudo-time parameter,
both lead to the same energy distribution,
$E=p/\theta=\tilde p/(\theta \rme^r)$, which demonstrates the
equivalence
\begin{equation}
(\theta,\ \Delta\theta,\ r)
\;\longleftrightarrow\;
(\theta \rme^{r},\ \Delta\theta\,\rme^{r},\ 0) \ .
\label{eq:rescaling_equivalence}
\end{equation}
Note finally that this derivation assumes an ancillary mode with an infinite
Fock space.
For a truncated Fock space (as in numerical simulations), the equivalence
only holds approximately, provided that the truncation faithfully represents
the squeezed states of the ancilla.

\section{Trotterized Controlled Evolution and Role of the Squeezed Ancilla}
\label{app:resource_scaling} 

In this Appendix, we qualitatively analyze the error introduced by the
first-order Trotter approximation to the controlled evolution. We then
examine how squeezing the ancilla affects the trade-off between circuit
depth, spectral resolution, and Trotter accuracy.

Following Sec.~\ref{sec:gate_decomposition}, we approximate the
controlled evolution by the first-order product formula
\begin{equation}
\label{eq:Trotter_app}
  \hat{U}(\theta) \simeq
  \left( \prod_k \exp\!\left(
    i\theta_k\,\hat{x}_{\mathrm{anc}} \otimes \hat{h}_k
  \right) \right)^{N},
\end{equation}
where $N = \theta/\Delta\theta$ is the number of Trotter steps and
$\theta_k = c_k \Delta\theta$. 
Since the
terms $\hat h_k$ do not commute, Eq.~\eqref{eq:Trotter_app} only
approximates the exact controlled operation $\hat U(\theta)$. For a
given physical input and an ancilla prepared in $\ket{r,0}_{\rm anc}$,
we denote by $\eta_r^{\rm Trotter}(\theta,N)$ the norm of the difference
between the exact and Trotterized output states.

Standard Trotter error bounds in the literature~\cite{suzuki1976generalized,childs2021trotter}
are of the form 
\begin{equation}\label{eq:bounded_trotter_error}
    \eta_0^{\rm Trotter}(\theta,N)
    =
    \mathcal{O}\!\left(\frac{\theta^2}{N}\right)
\end{equation}
but we should stress that this form relies on the boundedness of the 
operators $\hat{h}_k$. Because of the finite dimensionality of qubit 
Hilbert spaces, operators acting on them are automatically bounded
and this asymptotic behavior holds. 
The Pauli--Fierz Hamiltonian, however, contains unbounded bosonic operators,
such as $\hat{n}_{\mathrm{cav}}$ and $\hat{x}_{\mathrm{cav}}$, for which
these bounds may not hold, or hold only for suitable initial states, or
hold but not be tight~\cite{neidhardt2018remarks,mobus2024strongboundstrotter,burgarth2024strong}. 
Nevertheless, without delving into mathematical arguments, it may be argued that
in most cases of physical interest, error bounds either remain of the form of
Eq.~\eqref{eq:bounded_trotter_error} or retain a similar form
$\order{\theta^{\delta+1}/N^{\delta}}$, where $\delta>0$ depends on the initial 
state~\cite{burgarth2024strong,becker2025convergence}. In particular, 
our circuits essentially  span a finite-dimensional subspace of the 
bosonic Hilbert space (considering that the squeezing populates high levels 
only negligibly), so that the finite-dimensional error bounds are likely 
to apply~\cite{burgarth2023statedependent}.
Bearing in mind that the equivalence between squeezing
and time dilation established in Appendix~\ref{app:rescaling} is exact anyway,
our assumption that Eq.~\eqref{eq:bounded_trotter_error} applies to our case
will lead to a qualitatively correct discussion even if $\delta\neq1$,
as long as we only compare Trotter errors on the same initial state.

Let us first consider an ancilla prepared in the vacuum, without
squeezing ($r=0$). As discussed, for a first-order product formula, we assume the error of each
step to scale as the square of its duration:
\begin{equation}
    \eta_0^{\rm Trotter}(\theta,N)
    =
    \mathcal{O}\!\left(\frac{\theta^2}{N}\right)
    =
    \mathcal{O}\!\left(N\Delta\theta^2\right)
    =
    \mathcal{O}\!\left(\frac{1}{\sigma^2 N}\right) \ ,
    \label{eq:trotter_tradeoff}
\end{equation}
where we used $\Delta\theta=\theta/N$ and
Eq.~\eqref{eq:QPE_spectral_width} without squeezing, {\em i.e.}
$\sigma=(\sqrt2\,\theta)^{-1}$, the prefactor being set by the
commutators between the terms $\hat{h}_k$. This error fixes the number
of Trotter steps required to reach a given resolution: for a
targeted spectral width $\sigma$ and a targeted accuracy $\eta$,
Eq.~\eqref{eq:trotter_tradeoff} gives $N\sim 1/(\sigma^2\eta)$.
Combined with the resolution criterion of
Eq.~\eqref{eq:resolution_criterion}, resolving a Rabi splitting thus
requires at least $N\sim 1/(\Omega_R^2\,\eta)$ Trotter steps, {\em i.e.} the
cost of the protocol grows quadratically as the splitting decreases.
This number of steps directly sets the circuit depth, as discussed in
Sec.~\ref{sec:gate_cost}.
 
Let us now turn to the squeezed ancilla.
As discussed in Sec.~\ref{sec:spectral_resolution}, the spectral width
only depends on the product $\theta \rme^r$, which we denote as the
effective (or dilated) pseudo-time parameter
\begin{equation}
\theta_{\mathrm{eff}}\equiv\theta \rme^r,
\ \text{ so } \  
\sigma=\frac{1}{\sqrt{2}\,\theta_{\mathrm{eff}}} \ ,
\label{eq:theta_eff}
\end{equation}
such that the resolution $\sigma$ can be improved either by increasing $\theta$
or by squeezing the ancilla.
To see how squeezing affects Eq.~\eqref{eq:trotter_tradeoff}, let us
consider a given value $x$ of the ancillary position quadrature.
For this value, the circuit evolves the physical register over $N$
Trotter steps with a conditional step size $\Delta\theta\,x$.
Squeezing the momentum quadrature stretches the distribution of $x$
by a factor $\rme^r$, and thus all conditional step sizes by the same
factor.
As shown in Appendix~\ref{app:rescaling}, this leads at fixed $N$ to
the exact parameter equivalence
\begin{equation}
(\theta,\Delta\theta,r)\longleftrightarrow(\theta_{\mathrm{eff}},\Delta\theta_{\mathrm{eff}},0), \ 
\text{ with } \ 
\Delta\theta_{\mathrm{eff}}\equiv\Delta\theta\,\rme^r \ .
\label{eq:equivalence_main}
\end{equation}
Note that the equivalence of Eq.~\eqref{eq:equivalence_main} leaves the
number of steps unchanged, since $\theta_{\mathrm{eff}}/\Delta\theta_{\mathrm{eff}}=N$:
squeezing dilates each Trotter step rather than adding new ones.
Importantly, since the same equivalence holds for the exact controlled evolution,
the squeezed protocol has the same Trotter error as the unsqueezed
protocol run with $\theta_{\mathrm{eff}}$, so that
\begin{equation}
\eta^{\mathrm{Trotter}}_r(\theta,N)
=
\eta^{\mathrm{Trotter}}_0(\theta_{\mathrm{eff}},N)
=
\mathcal{O}\!\left(\frac{\theta_{\mathrm{eff}}^2}{N}\right) \ .
\label{eq:trotter_error_squeezed_state}
\end{equation}
Both the spectral width $\sigma$ (Eq.~\eqref{eq:theta_eff}) and the Trotter error are thus controlled by
$\theta_{\mathrm{eff}}$, whereas the circuit itself is defined by the
programmed parameters $\theta$, $N$ and $\Delta\theta=\theta/N$.
This distinction allows us to address two practical questions about
how squeezing trades spectral resolution against circuit resources and
Trotter accuracy (which are summarized in Table~\ref{tab:squeezing_budgets}).

The first question is: \textit{what do we gain from squeezing if both initial
circuit parameters $\theta$ and $N$ are kept fixed?}\linebreak
In this case, $\theta_{\mathrm{eff}}=\theta \rme^r$ increases by a factor
$\rme^r$, so that $\sigma$ is reduced by the same factor at no cost in
circuit depth.
In return, the effective step $\Delta\theta_{\mathrm{eff}}$ increases
similarly, at the cost of a Trotter error bound increased by a factor
$\rme^{2r}$.
This gain in resolution is therefore useful when the Trotter error of
the unsqueezed protocol leaves enough margin to absorb this increase.

The second question is motivated by spectroscopic applications:
\textit{what do we gain from squeezing at a fixed spectral width
$\sigma$?}
Fixing $\sigma$ amounts to fixing $\theta_{\mathrm{eff}}$, {\em i.e.} the
effective pseudo-time parameter that an unsqueezed protocol would require (see Eq.~\eqref{eq:equivalence_main}).
With squeezing, the programmed circuit parameter becomes
$\theta=\rme^{-r}\theta_{\mathrm{eff}}$, as in the original proposal of Liu
and co-workers~\cite{liu2016powerqumode}, which can be exploited in two
ways to save quantum circuit resources.

\textit{(i) At fixed $N$ Trotter steps (i.e. circuit depth),}  we may show that the programmed step $\Delta\theta$, and hence
each gate angle $\theta_k=c_k\Delta\theta$, is reduced by a factor $\rme^r$,
while the Trotter error remains unchanged (since $\theta_{\mathrm{eff}}$ and $N$
are fixed here, see Eq.~\eqref{eq:trotter_error_squeezed_state}). The smaller gate angles may shorten the execution time on hardware
where gate durations scale with the programmed angles, the price to pay
being the preparation of the squeezed ancilla.

\textit{(ii) At fixed programmed Trotter step $\Delta\theta$,}
the shorter pseudo-time parameter $\theta=\rme^{-r}\theta_{\mathrm{eff}}$
reduces the number of Trotter steps required to reach the same ideal
energy resolution $\sigma$, such as
\begin{equation}
    N = \frac{\theta}{\Delta\theta}
      = \rme^{-r}\,\frac{\theta_{\mathrm{eff}}}{\Delta\theta}
      = \rme^{-r}N_{0} \ ,
\end{equation}
where $N_0$ is the step count of the unsqueezed protocol
at the same programmed step $\Delta\theta$. 
The depth of the Trotterized evolution thus decreases exponentially
with $r$. This reduction comes at the cost of Trotter accuracy:
the same effective evolution parameter $\theta_{\mathrm{eff}}$ is now
divided into fewer steps, each of new effective size $\rme^r\Delta\theta$.
The global first-order Trotter error bound therefore increases by a
factor of $\rme^r$. This depth reduction is useful as long as the resulting
error remains within the target tolerance.
As a guide for the reader, note again that all these scenarios focused on squeezing have been summarized in Table~\ref{tab:squeezing_budgets}.

\begin{table}[t]
\centering
\setlength{\tabcolsep}{4pt}
\begin{tabular}{lccc}
\hline\hline
Quantities fixed & $\sigma$ & Angles / depth & Trotter error \\
\hline
$\theta$, $N$ & $\times \rme^{-r}$ & unchanged & $\times \rme^{2r}$ \\
$\sigma$, $N$ & fixed & angles $\times \rme^{-r}$ & unchanged \\
$\sigma$, $\Delta\theta$ & fixed & depth $\times \rme^{-r}$ & $\times \rme^{r}$ \\
\hline\hline
\end{tabular}
\caption{Effect of squeezing the ancilla by a factor $\rme^r$, relative to
the unsqueezed protocol, depending on which quantities are held fixed.}
\label{tab:squeezing_budgets} 
\end{table}

\section{Conditional Quadratic Phase Gate}
\label{app:gate_identities}

In this appendix, we show how the conditional quadratic phase gate
$\exponential(\rmi t'\,\hat x^2\otimes\hat Z)$, required in
Sec.~\ref{subsec:hybrid_circuit} for the light--matter interaction, can
be decomposed into elementary gates from Table~\ref{tab:gates}.
Here, $\hat x$ denotes the position quadrature of either the ancilla or
the cavity mode, $\hat Z$ acts on a given qubit, and identity operators
are kept implicit in sums of operators acting on different subsystems.
The idea is similar to the one used for the cavity term: a cubic phase
gate is conjugated by conditional displacements, which shift the position
quadrature by an amount depending on the state of the qubit.

To proceed, let us first note that for a real parameter $s$, the
conditional displacement of Table~\ref{tab:gates} reads
\begin{equation}
\widehat{\mathrm{CD}}\left(\frac{s}{\sqrt2}\right)
=
\exp(\frac{s}{\sqrt2}(\hat b^\dagger-\hat b)\hat Z)
=
\exp(-\rmi s\,\hat p\hat Z) \ .
\label{eq:CD_momentum}
\end{equation}
Since $\hat Z$ commutes with both quadratures, Campbell's identity ({\em cf.} Eq.~\eqref{eq:campbell})
truncates after the first commutator, and we obtain
\begin{equation}
\widehat{\mathrm{CD}}\left(\frac{-s}{\sqrt2}\right)
\hat x\,
\widehat{\mathrm{CD}}\left(\frac{s}{\sqrt2}\right)
=
\hat x+s\hat Z \ .
\label{eq:CD_conjugation}
\end{equation}
In other words, the conditional displacement shifts the position quadrature
by $\pm s$, depending on the state of the qubit.

Applying Eq.~\eqref{eq:CD_conjugation} to a cubic phase gate
$\hat V(\gamma)=\exponential(\rmi\gamma\hat x^3)$, and using $\hat Z^2=\bbI$, we
then obtain
\begin{multline}
\widehat{\mathrm{CD}}\left(\tfrac{-s}{\sqrt2}\right)
\hat V(\gamma)\,
\widehat{\mathrm{CD}}\left(\tfrac{s}{\sqrt2}\right) \\
\begin{aligned}
&=
\rme^{\rmi\gamma(\hat x+s\hat Z)^3}
\\
&=
\rme^{\rmi\gamma(\hat x^3+3s\,\hat x^2\otimes\hat Z+3s^2\hat x+s^3\hat Z)} \ .
\end{aligned}
\label{eq:CD_cubic}
\end{multline}
As readily seen, the exponent now contains the targeted term
$\hat x^2\otimes\hat Z$, together with three additional contributions.
Importantly, all these terms commute with each other, such that the
exponential factorizes exactly.
The additional contributions can thus be removed individually: the cubic
term by a second cubic phase gate, the linear term by a displacement, and
the last term by a single-qubit rotation.
This leads to the exact decomposition
\begin{multline}
e^{\rmi t'\hat x^2\otimes\hat Z}
=
\hat R^{Z}(2\gamma s^3)\,
\hat D\left(\tfrac{-3\rmi\gamma s^2}{\sqrt2}\right)
\hat V(-\gamma)
\\
\times
\widehat{\mathrm{CD}}\left(\tfrac{-s}{\sqrt2}\right)
\hat V(\gamma)\,
\widehat{\mathrm{CD}}\left(\tfrac{s}{\sqrt2}\right) \ ,
\end{multline}
with $t'=3\gamma s$.
Combined with Eq.~\eqref{eq:seed_int}, this provides the seed gate of the
light--matter interaction using only two conditional displacements and
two cubic phase gates per conditional quadratic phase gate, in addition to
the beamsplitters.

\bibliography{biblio}

\end{document}

%% file: preamble.tex
\usepackage{amsmath, amssymb}
\usepackage[scr]{rsfso}
\usepackage{physics}
\usepackage{tensor}
\usepackage{siunitx}
\usepackage{graphicx}
\usepackage{chemfig}
\usepackage{bm, bbm}
\usepackage{cancel}
\usepackage{tikz-cd}
\usepackage{quantikz}

\newcommand{\bbC}{\mathbb{C}}

\newcommand{\bbI}{\mathbb{I}}

\newcommand{\bbR}{\mathbb{R}}

\newcommand{\rme}{\mathrm{e}}
\newcommand{\rmi}{\mathrm{i}}

\newcommand{\fointrv}[2]{\left [ #1 \, ; #2 \right [} 

\newcommand{\wideop}[1]{\widehat{\rm #1}}

\renewcommand{\dag}{\dagger}

\newcommand{\SE}{\mathrm{SE}}

\newcommand{\squad}[1]{%
    \newcount\mycount%
    \mycount=0%
    \loop%
        \ifnum\mycount<#1%
            \quad%
            \advance\mycount by 1%
    \repeat%
}

\makeatletter
\let\save@mathaccent\mathaccent
\newcommand*\if@single[3]{%
  \setbox0\hbox{${\mathaccent"0362{#1}}^H$}%
  \setbox2\hbox{${\mathaccent"0362{\kern0pt#1}}^H$}%
  \ifdim\ht0=\ht2 #3\else #2\fi
  }
\newcommand*\rel@kern[1]{\kern#1\dimexpr\macc@kerna}
\newcommand*\wideaccent[2]{\@ifnextchar^{{\wide@accent{#1}{#2}{0}}}{\wide@accent{#1}{#2}{1}}}
\newcommand*\wide@accent[3]{\if@single{#2}{\wide@accent@{#1}{#2}{#3}{1}}{\wide@accent@{#1}{#2}{#3}{2}}}
\newcommand*\wide@accent@[4]{%
  \begingroup
  \def\mathaccent##1##2{%
    \let\mathaccent\save@mathaccent
    \if#42 \let\macc@nucleus\first@char \fi
    \setbox\z@\hbox{$\macc@style{\macc@nucleus}_{}$}%
    \setbox\tw@\hbox{$\macc@style{\macc@nucleus}{}_{}$}%
    \dimen@\wd\tw@
    \advance\dimen@-\wd\z@
    \divide\dimen@ 3
    \@tempdima\wd\tw@
    \advance\@tempdima-\scriptspace
    \divide\@tempdima 10
    \advance\dimen@-\@tempdima
    \ifdim\dimen@>\z@ \dimen@0pt\fi
    \rel@kern{0.6}\kern-\dimen@
    \if#41
      #1{\rel@kern{-0.6}\kern\dimen@\macc@nucleus\rel@kern{0.4}\kern\dimen@}%
      \advance\dimen@0.4\dimexpr\macc@kerna
      \let\final@kern#3%
      \ifdim\dimen@<\z@ \let\final@kern1\fi
      \if\final@kern1 \kern-\dimen@\fi
    \else
      #1{\rel@kern{-0.6}\kern\dimen@#2}%
    \fi
  }%
  \macc@depth\@ne
  \let\math@bgroup\@empty \let\math@egroup\macc@set@skewchar
  \mathsurround\z@ \frozen@everymath{\mathgroup\macc@group\relax}%
  \macc@set@skewchar\relax
  \let\mathaccentV\macc@nested@a
  \if#41
    \macc@nested@a\relax111{#2}%
  \else
    \def\gobble@till@marker##1\endmarker{}%
    \futurelet\first@char\gobble@till@marker#2\endmarker
    \ifcat\noexpand\first@char A\else
      \def\first@char{}%
    \fi
    \macc@nested@a\relax111{\first@char}%
  \fi
  \endgroup
}
\makeatother